\PassOptionsToPackage{hypertexnames=false,hyperfootnotes=false}{hyperref}
\documentclass[fleqn,usenatbib]{mnras}

\usepackage{newtxtext,newtxmath}

\usepackage[T1]{fontenc}

\DeclareRobustCommand{\VAN}[3]{#2}
\let\VANthebibliography\thebibliography
\def\thebibliography{\DeclareRobustCommand{\VAN}[3]{##3}\VANthebibliography}

\usepackage{graphicx}	
\usepackage{amsmath}	
\usepackage{xcolor}	
\newcommand{\iter}{i}
\usepackage{algorithm}	
\usepackage{algpseudocode}
\usepackage{tikz}	
\usetikzlibrary{positioning,calc,arrows.meta}
\title{A necessary and sufficient criterion for live-point independence in MCMC-based nested sampling}

\author[C.~Talbot]{
Colm Talbot,$^{1,2}$\thanks{colm.talbot@princeton.edu}
Metha Prathaban$^{3}$
\\
$^{1}$Research Computing, Princeton University, Princeton, NJ 08544, USA\\
$^{2}$Department of Physics, Princeton University, Princeton, NJ 08544, USA\\
$^{3}$School of Mathematical Sciences, University of Southampton, UK
}

\date{Accepted XXX. Received YYY; in original form ZZZ}

\pubyear{2026}

\begin{document}
\label{firstpage}
\pagerange{\pageref{firstpage}--\pageref{lastpage}}
\maketitle

\begin{abstract}
Nested sampling is widely used in astrophysics, and many implementations generate each new live point by running a short Markov chain from an existing live point.
Reliable inference requires that the live points remain independent draws from the constrained prior, which requires each new point to be independent of its start point.
Existing diagnostics can detect failures but cannot confirm success.
For example, the likelihood insertion index test of \citet{Fowlie2020} can pass if the new point is a small perturbation of the start point.
We show that its ranking argument holds for any score comparing a point with the start of the chain, such as the distance between them, giving tests with an exact null distribution at every iteration.
Distance scores alone are not sufficient in general: we construct samplers that pass such tests while remaining dependent on their start point.
We then prove that, for a reversible sampler that takes an even, pre-specified number of steps, the expected value of a suitable distance score equals that of an independent draw if and only if the new point is independent of its start.
The resulting test also estimates the size of any dependence, but cannot resolve dependence on scales smaller than the separation between live points.
On a series of toy problems, we demonstrate that our tests detect dependence that existing tests miss.
\end{abstract}


\section{Introduction}

Since the introduction of the nested sampling algorithm~\citep{Skilling2004} over two decades ago, it has become a key algorithm employed in astrophysics and beyond~\citep[see][for a review]{Buchner2021a}.
Its ability to compute the Bayesian evidence for different models also makes it a natural tool for model selection.
Key to the uptake of the algorithm has been the development and public release of a range of implementations and extensions of the original algorithm~\citep[e.g.,][]{Feroz2009, Buchner2014a, Veitch2015, Brewer2016, Speagle2020, Buchner2021b, CPNest, Williams2021}.

The nested sampling algorithm computes the Bayesian evidence ${\cal Z}$ (a.k.a., the marginal likelihood) for data $d$ given a model ${\cal M}$
\begin{equation}
    {\cal Z}(d | {\cal M}) = \int {d^{D}\theta\,} \pi(\theta | {\cal M}) {\cal L}(d | \theta, {\cal M}).
\end{equation}
Here $\pi$ is the prior distribution for the $D$-dimensional parameters $\theta$, and ${\cal L}$ is the likelihood of observing the data under the model ${\cal M}$.
For each likelihood level $\lambda$, define the prior volume enclosed by that level,
\begin{equation}
    X(\lambda) = \int {d^{D}\theta}\, \pi(\theta | {\cal M}) \Theta({\cal L}(d | \theta, {\cal M}) - \lambda),
\end{equation}
where $\Theta$ is the Heaviside step function,
i.e., the fraction of the prior mass where the likelihood exceeds $\lambda$.
Writing ${\cal L}(X)$ for the inverse of this relation, the evidence becomes a one-dimensional integral,
\begin{equation}
    {\cal Z}(d | {\cal M}) = \int_{0}^{1} dX\, {\cal L}(X).
\end{equation}
The central insight of nested sampling is that one can approximate this one-dimensional integral by drawing an initial pool of ``live'' points from the full prior volume and repeatedly replacing the lowest likelihood point with a new point with a higher likelihood drawn from the prior distribution.
At each replacement, the enclosed prior volume shrinks by a factor $t_{i} = X_{i}/X_{i-1}$.
If the $N$ live points are independent draws from the prior restricted to ${\cal L} > {\cal L}_{i-1}$, the volumes they enclose are independent and uniform on $[0, X_{i-1}]$, so $t_{i}$ is the largest of $N$ uniform numbers on $[0, 1]$, with $p(t_{i}) = N t_{i}^{N-1}$ and $\langle \log t_{i} \rangle = -1/N$.
The volumes $X_{i}$ can therefore be estimated and the integral approximated by numerical quadrature
\begin{equation}
    {\cal Z}(d | {\cal M}) \approx \sum_{i} {\cal L}_{i} w_{i}, \qquad w_{i} = X_{i-1} - X_{i}.
\end{equation}
The terms in the sum are proportional to the posterior weight of each sample.
A consequence of this is that nested sampling generates samples from the posterior probability distribution as a side product.
If the live points are not independent, the volume compression rate is not guaranteed to hold, and the evidence estimate and posterior sampling may be biased.

Implementing this algorithm requires specifying a few things:
\begin{itemize}
    \item The size of the pool of live points.
    In principle, nested sampling can be performed with a single live point, however, such an analysis will be subject to significant numerical uncertainties.
    In addition, having a large pool of live points can make sampling from the constrained prior much more efficient.
    Further, the number of live points does not have to be fixed during the analysis and can be adaptively tuned to optimise either the calculation of the evidence or posterior~\citep[e.g.,][]{Higson2019a}.
    \item When to terminate the algorithm.
    There is no fundamental point at which the nested sampling analysis is finished, although many useful criteria have been proposed and implemented, see~\cite{Speagle2020} for a detailed discussion of different termination conditions.
    \item How to generate new points from the constrained prior.
    How the constrained prior is sampled is crucial to the algorithm.
    Many methods have been proposed that balance the computational efficiency with the robustness of exploration.
    Existing tests check necessary conditions, but none guarantees that the new point is an independent draw.
\end{itemize}

In this work, we focus on the widely used class of implementations that generate each new point by running a Markov chain Monte Carlo (MCMC) chain, starting from one of the current live points.
The analysis assumes that the live points remain independent draws from the constrained prior; for a reversible chain, this requires that the new point is independent of the point the chain started from, and existing tests cannot establish this.
For example, the likelihood insertion index test of~\citet{Fowlie2020} is not guaranteed to detect a sampler that returns a point very close to a randomly chosen live point. 
In addition to affecting volume estimation, if the live points at any iteration deviate from the expected distribution, any proposal method that uses the current live points will provide further biased draws.

In Section~\ref{sec:framework} we state what a test of chain-based replacement should check, derive an exact per-iteration null distribution for any score, and show that some existing tests are special cases of this framework.
In Section~\ref{sec:sufficiency} we show that tests based on distance scores are not sufficient in general, and prove that they become sufficient when the $n$-step Markov kernel is positive.
We then present rules implementations should follow to satisfy our conditions.
We describe the resulting calibrated test, an estimate of the size of any dependence in Section~\ref{sec:practice}.
We present numerical experiments in Section~\ref{sec:experiments} and discuss limitations and previous work in Section~\ref{sec:discussion}.
In the main text we focus on the intuition behind each result, and collect the formal statements and proofs in Appendix~\ref{app:proofs}.

\section{Testing chain-based replacement}\label{sec:framework}

There is a rich and continuing discussion of diagnostics for nested sampling~\citep[e.g.,][]{Buchner2014b, Higson2019b, Fowlie2020, Buchner2021a}.
In this section we set out what a diagnostic for chain-based replacement should check, and show that a single permutation-invariance argument gives an exact per-iteration null distribution for a broad family of tests.
Existing tests, and the natural distance-based ones, are special cases of this family.

\subsection{What we want to guarantee}\label{sec:setup}

Consider iteration $\iter$ of the sampler, with likelihood threshold ${\cal L}_{\iter}$ and constrained prior $\pi_{\iter} \equiv \pi_{{\cal L} > {\cal L}_{\iter}}$.
We write $N \equiv n_{\rm live}$ for the number of live points and $n \equiv n_{\rm steps}$ for the number of MCMC steps.
After the dead point is removed there are $N - 1$ surviving live points.
One of them, $\theta_{j}$, is chosen uniformly at random as the start of the chain, and the remaining $N - 2$ survivors, excluding both $\theta_{j}$ and the dead point, form the set ${\cal C}_{\iter}$ of other live points.
We write $p_{n}(\varphi \,|\, \theta_{j})$ for the probability density of the new point $\varphi$ after $n$ steps, given that the chain started at $\theta_{j}$.\footnote{A Metropolis chain can reject every proposal, so $p_{n}$ generally contains a delta function at $\varphi = \theta_{j}$. This changes nothing below except where we say so; Appendix~\ref{app:proofs} uses notation that handles it directly.}
We assume throughout that the chain is invariant; it evolves one point drawn from the constrained prior into another point drawn from the same distribution,
\begin{equation}\label{eq:invariance}
    \int d^{D}\theta_{j}\, \pi_{\iter}(\theta_{j})\, p_{n}(\varphi \,|\, \theta_{j}) = \pi_{\iter}(\varphi).
\end{equation}
The MCMC proposal may also depend on the other live points, as for ensemble proposals that step along differences between live points; in that case the start point must not be among the points the proposal draws on (Section~\ref{sec:ensemble}).
It is not enough for the new point on its own to be distributed as $\pi_{\iter}$:
any invariant chain achieves that, including one that never moves.
What matters is the \emph{joint} behaviour of the start and end points.

Specifically, the property we want at each iteration, ${\cal H}_{0}$, is that the chain forgets where it started:
\begin{equation}\label{eq:h0-density}
    {\cal H}_{0}: \quad p_{n}(\varphi \,|\, \theta_{j}) = \pi_{\iter}(\varphi) \quad \text{for every start point } \theta_{j}.
\end{equation}
Multiplying both sides by $\pi_{\iter}(\theta_{j})$ gives an equivalent form: the joint density of the start and new points factorises, $p(\theta_{j}, \varphi) = \pi_{\iter}(\theta_{j})\, \pi_{\iter}(\varphi)$, so the pair looks exactly like two independent draws from the constrained prior.
The first form is the natural description of a good sampler, and the second is the form our tests work with.
If the kernel also depends on the other live points ${\cal C}_{\iter}$, ${\cal H}_{0}$ must hold whatever those points are, $p_{n}(\varphi \,|\, \theta_{j}, {\cal C}_{\iter}) = \pi_{\iter}(\varphi)$, so that the new point is independent of the start point and of the other live points together, not just of each separately.
Appendix~\ref{app:setup} states ${\cal H}_{0}$ formally and describes why this is the correct condition.

\subsection{An exact per-iteration null for any score}\label{sec:necessity}

All tests in this paper rest on one observation (Lemma~1, Appendix~\ref{app:lemma1}).
Under ${\cal H}_{0}$ the new point is just one more independent draw from the constrained prior, indistinguishable from the other live points.
Pick any \emph{score} $s(x, y)$ that compares a point $y$ with the start point $x$, for example the distance between them, and compute it for the new point and the $N - 2$ other live points.
Whatever score we choose, the new point's score is equally likely to fall anywhere in the ranking of these $N - 1$ scores, and on average it equals their mean.
Writing $R_{\iter}$ for the rank of the new point's score and $\bar{s}_{\iter}$ for the mean of the $N - 1$ scores,
\begin{align}
    {\rm Pr}(R_{\iter} = r) &= \frac{1}{N - 1} \quad \text{for } r = 0, \dots, N - 2, \label{eq:lemma1}\\
    \left\langle s(\theta_{j}, \varphi) - \bar{s}_{\iter} \right\rangle &= 0. \label{eq:lemma1-mean}
\end{align}
These are exact statements about a single iteration, for any $N$, with no asymptotic approximation.
The tests differ only in the choice of score.
Apart from the likelihood, the scores we use depend only on the separation $r = x - y$ of the two points and are large when the points are close, so we write them as $k(x, y) = \kappa(r)$.
We consider three such scores, compared in Section~\ref{sec:choice-of-score}:
\begin{align}
    k(x, y) &= e^{-||x - y||^{2}/2h^{2}} &\text{(Gaussian, with bandwidth } h\text{)}, \label{eq:score-gaussian}\\
    k(x, y) &= -||x - y||^{\alpha}, &\text{(energy distance)}, \label{eq:score-energy} 0 < \alpha < 2\\
    k(x, y) &= -\log||x - y|| &\text{(log distance)}. \label{eq:score-log}
\end{align}

\subsection{Relation to existing tests}\label{sec:special-cases}

\paragraph{Likelihood insertion index.}
\citet{Fowlie2020} showed that if each new point is an independent draw from the constrained prior, its insertion index (the number of live points with lower likelihood) is uniformly distributed, and compared the observed indices with this distribution to obtain a $p$-value.
Up to whether the start point is included in the comparison, this is Lemma~1 with the score $s(x, y) = {\cal L}(y)$.
This score ignores the start point, so the test checks that new points have the right distribution, but it cannot detect dependence on where the chain started.
For example, a sampler that returns a tiny perturbation of a randomly chosen live point produces correctly distributed new points that are clearly not independent draws, and at any single iteration this test is not guaranteed to detect it; over a run, the resulting degradation of the live set may still be detected.
Similarly, for a model with an exact symmetry the test cannot tell which mode a new point is in, so it can be passed while preferentially sampling one mode.

\paragraph{Jump distances.}
A related diagnostic is the relative jump distance (RJD) of~\citet{Buchner2014b,Buchner2024}, the Mahalanobis distance between the start and end of the walk, divided by a reference distance.
Specifically, the RJD uses a bootstrap estimate of the typical nearest-neighbour separation between live points.
A nested sampling analysis is summarised by the geometric mean of the RJD and by the fraction of jumps with RJD $> 1$; \citet{Buchner2024} associates trustworthy runs empirically with a geometric mean above 1.1, or a fraction above 0.7.
The geometric mean is the exponential of the average log jump distance relative to the typical distance, so it is closely related to the log-distance score of Section~\ref{sec:choice-of-score}, centred on a fixed reference scale rather than on the distances from the same start point to the other live points.
The RJD targets a walk that does not travel far enough from its start, but because it compares the jump with a single scale its thresholds must be calibrated empirically.
\citet{Buchner2024} motivates the RJD by the expected squared jump distance, which corresponds to the score $-||x - y||^{2}$ discussed in Section~\ref{sec:scores-qualify}, and describes good mixing in this sense as necessary, but not sufficient, for a correct result.

\paragraph{Distance insertion index.}

A natural combination of the previous two tests is to rank the jump distance with the distances between other pairs of live points.
We define the distance insertion index $R_{\iter}$ as the number of pairs of live points, other than $(\theta_{j}, \varphi)$, that are closer together than $\theta_{j}$ and $\varphi$.
Under ${\cal H}_{0}$, and provided the start point is chosen uniformly from the surviving live points (Section~\ref{sec:implementation}), all $N$ points are independent draws from $\pi_{\iter}$, so relabelling them does not change their joint distribution, and the pair $(\theta_{j}, \varphi)$ is equally likely to hold any place in the list:
$R_{\iter}$ is uniform on $\{0, \dots, N(N - 1)/2 - 1\}$ (Lemma~1(c), Appendix~\ref{app:lemma1}).
We use the Mahalanobis distance with a diagonal covariance matrix given by the variance in each dimension of all $N$ points.
The most common case when a chain fails to find an independent point is that the new point is closer to the start than an independent point would be, so the index is skewed towards small values.
This is particularly clear for multi-modal targets when the proposal cannot easily jump between modes.
With two well-separated and equally weighted modes, about half of the pairs lie in different modes and are longer than any jump within a mode, so the index of a chain that stays in its starting mode is no more than about half its largest value.

Each of these tests compares the new point with the other live points in a particular way.
The likelihood test cannot see where the chain started.
The distance tests can, but, as we show next, comparing distances alone does not in general guarantee that the new point is independent of the start.
Section~\ref{sec:sufficiency} identifies when it does.

\section{When is a score sufficient?}\label{sec:sufficiency}

Lemma~1 shows that every score gives a valid test: if the sampler is perfect, the test passes.
The converse is the interesting question.
If a test based on a distance score passes, is the sampler necessarily perfect?

\subsection{A single distance summary is not sufficient}\label{sec:counterexamples}

In general, no.
Each of the following kernels leaves its target invariant but violates ${\cal H}_{0}$.
Distances are Euclidean (chordal), with the circle and torus embedded in $\mathbb{R}^{2}$ and $\mathbb{R}^{4}$.

\begin{itemize}
    \item[(A)] \emph{Direction is invisible.}
    $\pi$ is uniform on a circle, with positions measured in turns.
    The kernel rotates forward by a uniform amount in $[0, \tfrac{1}{2})$.
    The new point always lies in the half-circle ahead of the start, so knowing the start rules out half of the circle.
    However, the separation from the start is uniform on $[0, \tfrac{1}{2}]$, exactly as for an independent point.
    The kernel is not reversible.

    \item[(B)] \emph{Direction is invisible, even for a reversible kernel.}
    $\pi$ is uniform on the torus $T^{2}$ with coordinates $(u, v)$.
    The kernel adds a step $(\delta u, \delta v)$ uniform on $[-\tfrac{1}{2}, \tfrac{1}{2}]^{2}$ conditioned on $\delta u \, \delta v \ge 0$.
    The step distribution is symmetric, so this is a reversible Metropolis kernel with acceptance probability one, and knowing the start again rules out half of the space.
    Flipping the sign of $\delta v$ preserves distance, so the distance from the start has the same distribution as for an independent point.
    Along $u - v$ the start and end points are positively correlated; along $u + v$ they are negatively correlated, and the two cancel in any function of distance.

    \item[(C)] \emph{A single average can cancel.}
    $\pi$ is uniform on the circle, and the kernel adds a step with density $q(t) = 1 + \tfrac{1}{4}\cos 2\pi t - \tfrac{1}{2}\cos 4\pi t$ on $[-\tfrac{1}{2}, \tfrac{1}{2})$, which is symmetric and therefore reversible.
    Writing $\rho_{m} = \langle \cos 2\pi m t \rangle_{q}$ for the start/end correlation of $\cos 2\pi m \theta$, we have $\rho_{1} = \tfrac{1}{8}$ and $\rho_{2} = -\tfrac{1}{4}$.
    Since $-\log|2\sin\pi t| = \sum_{m \ge 1} \cos(2\pi m t)/m$, the mean log-distance drift is $\sum_{m} \rho_{m}/m = \tfrac{1}{8} - \tfrac{1}{8} = 0$.
    The distance distribution does differ here, so a full rank test detects it, a test based on the log score does not.

    \item[(D)] \emph{The new point can be too far.}
    $\pi$ is an equal mixture of two well-separated modes, and the kernel draws a fresh point within a mode, switching modes with probability $p$.
    The start/end correlation of the mode label is $1 - 2p$.
    For $p > \tfrac{1}{2}$ the new point is further from the start than an independent point, and the drift of a distance score has the opposite sign to the usual failure.
    If some iterations behave like $p < \tfrac{1}{2}$ and others like $p > \tfrac{1}{2}$, the two failures can cancel when averaged over the run.
\end{itemize}

In example (A) the kernel is not reversible, so the start and end points are not exchangeable.
In examples (B)--(D), some feature of the start point is \emph{negatively} correlated with the same feature of the end point.
The rest of this section shows that ruling these two failures out is enough.

\subsection{Positive kernels}\label{sec:positive}

\paragraph{The drift.}
From here on we limit ourselves to distance-based scores $k(x, y) = \kappa(||x - y||)$, which are large when the points are close.
The question we ask of the sampler is whether the new point is closer to the start than an independent live point would be, on average.
We call the difference the \emph{drift},
\begin{align}\label{eq:drift}
    \Delta^{k}_{\iter}
    &= \left\langle k(\theta_{j}, \varphi) \right\rangle - \left\langle k(\theta_{j}, \theta_{l}) \right\rangle \nonumber\\
    &= \int d^{D}\theta_{j} d^{D}\varphi\, \pi_{\iter}(\theta_{j}) \left[p_{n}(\varphi \,|\, \theta_{j}) - \pi_{\iter}(\varphi)\right] k(\theta_{j}, \varphi),
\end{align}
where $\theta_{l}$ is one of the other live points and the averages are over everything that is random at iteration $\iter$, with the live points correctly distributed.
The second line compares the actual transition density with that of a perfect sampler, weighted by how close the two points are.
$\Delta > 0$ means too close, $\Delta < 0$ too far, and $\Delta = 0$ correct on average.

\paragraph{Chains that never overshoot.}
Three of the counterexamples above have some function of position (\emph{feature}) that is negatively correlated between the start and end of the chain.
We call a reversible chain of $n$ steps \emph{positive} if this never happens:
\begin{equation}\label{eq:positivity}
    {\rm Cov}\left(f(\theta_{j}), f(\varphi)\right) \ge 0
    \quad \text{for every feature } f.
\end{equation}
A positive kernel never systematically \emph{overshoots}: for every feature, a start point that is high in that feature never makes the end point tend to be low in it.

Any reversible chain run for an even number of steps is positive (Lemma~2, Appendix~\ref{app:positive}).
To see why, consider the state of the chain $\psi$ after $m$ of the $2m$ steps.
We can write
\begin{align}
    \pi_{i}(\theta_{j}) p_{2m}(\varphi \,|\, \theta_{j})
    &= \int d^{D}\psi\, \pi_{i}(\theta_{j}) p_{m}(\varphi \,|\, \psi)\, p_{m}(\psi \,|\, \theta_{j}) \\
    &= \int d^{D}\psi\, \pi_{i}(\psi) p_{m}(\varphi \,|\, \psi)\, p_{m}(\theta_{j} \,|\, \psi),
\end{align}
which is symmetric in $\theta_{j}$ and $\varphi$, and the second line follows from reversibility.
We can show that
\begin{equation}
    {\rm Cov}\left(f(\theta_{j}), f(\varphi)\right)
    = \int d^{D}\psi\, \pi_{\iter}(\psi) \left[\bar{f}(\psi) - \langle f \rangle\right]^{2} \ge 0,
\end{equation}
where $\bar{f}(\psi) = \int d^{D}\theta\, p_{m}(\theta \,|\, \psi)\, f(\theta)$ is the expected value of the feature $m$ steps from the midpoint, and $\langle f \rangle$ is its average over the constrained prior.
With an odd number of steps there is no exact midpoint, and overshooting is possible.

Lemma~2 is the operator form of the classical result that even-lag autocovariances of a reversible chain are non-negative~\citep{Geyer1992}.
Some samplers have a stronger property: a single step is already positive, so the chain is positive for every $n$, not only even $n$.
\citet{RudolfUllrich2013} show this, independent of the state space and the stationary distribution, for hit-and-run, the random-scan Gibbs sampler, the simple slice sampler (which draws exactly from the level set), and the Metropolis algorithm with a positive proposal, which includes a uniform target on a likelihood-constrained region.
A Gaussian random walk is a positive proposal, because its proposal density has a positive Fourier transform.
A proposal drawn uniformly from an ellipsoid is not, because the Fourier transform of a uniform ball changes sign, so that result does not cover it; Lemma~2 covers it whenever $n$ is even.

\subsection{Sufficiency}\label{sec:sufficiency-results}

Our main result, Proposition~1 (Appendix~\ref{app:prop1}), is that positivity is all that is missing.
If the chain never overshoots, and the score compares points on every length scale, then the new point can never be further from the start than an independent live point is on average.
It is closer on average unless it is genuinely independent of the start.
So a drift of zero guarantees independence, and any dependence shows up as a positive drift.

The reason is easiest to see in Fourier space.
Write the score as a function of the separation $r = \theta_{j} - \varphi$ and expand it in plane waves,
\begin{equation}\label{eq:score-fourier}
    k(r) = \int d^{D}\xi\, \tilde{k}(\xi)\, e^{\mathrm{i} \xi \cdot r},
\end{equation}
where $\tilde{k}(\xi)$ is the Fourier transform of the score.
For the scores we use, $\tilde{k}(\xi) > 0$ at every wavevector $\xi$.\footnote{For the energy-distance and log scores the Fourier transform diverges at $\xi = 0$; the divergent part is a constant that cancels in the drift. Appendix~\ref{app:prop1} handles this directly.}
Substituting Eq.~\eqref{eq:score-fourier} into Eq.~\eqref{eq:drift} gives
\begin{equation}\label{eq:drift-spectral}
    \Delta^{k}_{\iter} = \int d^{D}\xi\, \tilde{k}(\xi)\, C(\xi),
\end{equation}
where $C(\xi)$ is the cross-power spectrum of the start and new points
\begin{equation}\label{eq:cross-power}
    C(\xi) = {\rm Cov}\left(\cos \xi \cdot \theta_{j}, \cos \xi \cdot \varphi\right)
    + {\rm Cov}\left(\sin \xi \cdot \theta_{j}, \sin \xi \cdot \varphi\right).
\end{equation}
We know that the covariance is non-negative and so $\tilde{k}$ is strictly positive, therefore the drift is only zero when the covariance is zero at every scale.
Without positivity some covariances are negative and can cancel the positive ones, as in examples (B)--(D).

We only require the score is positive at all scales, not how large it is.
Using the Cauchy--Schwarz inequality, we can bound the covariance for any feature
\begin{equation}\label{eq:quantitative}
    {\rm Cov}\left(f(\theta_{j}), f(\varphi)\right) \le \Delta^{k}_{\iter} \int d^{D}\xi\, \frac{|\tilde{f}(\xi)|^{2}}{\tilde{k}(\xi)}
\end{equation}
and see that our test is most sensitive to features which vary on scales comparable to the score.
The Gaussian score~\eqref{eq:score-gaussian} has a Gaussian window, $\tilde{k}(\xi) \propto e^{-h^{2}|\xi|^{2}/2}$, and so acts as a low-pass filter: dependence on scales much shorter than $h$ is effectively unconstrained;
to combat this we recommend testing several bandwidths at once (Section~\ref{sec:multi-scale}).

\subsection{Which scores qualify}\label{sec:scores-qualify}
The Gaussian and energy-distance scores (Eqs~\ref{eq:score-gaussian} and~\ref{eq:score-energy}) have Fourier transforms $\tilde{k}(\xi) \propto e^{-h^{2}|\xi|^{2}/2}$ and $\tilde{k}(\xi) \propto |\xi|^{-D-\alpha}$ respectively.
Both are positive at every wavevector, and so is either score's transform after a fixed rescaling of the coordinates, such as a diagonal Mahalanobis scaling.
The log-distance score (Eq.~\ref{eq:score-log}) qualifies as the limit $\alpha \to 0$ of the energy distance, provided its average is finite.
The squared distance, $-||r||^{2}$ (the energy distance with $\alpha = 2$), does not qualify: its Fourier transform is concentrated entirely at $\xi = 0$, so its drift is just the sum of the covariances of the coordinates between start and end, $\Delta = 2\,{\rm tr}\,{\rm Cov}(\theta_{j}, \varphi)$.
This is the score behind the expected squared jump distance (Section~\ref{sec:special-cases}); for positive kernels it is non-negative, but it is not sufficient.
Appendix~\ref{app:scores-qualify} gives the details.
A valid score must respond to differences between points at every length scale.
The squared distance only responds to the overall linear trend, so it would miss, for example, case F below, where the kernel is positive but the coordinates are uncorrelated between start and end.

\paragraph{The distance insertion index.}\label{sec:rank-only}
The distance insertion index of Section~\ref{sec:special-cases} only uses the ordering of the distances, so it needs no choice of score or bandwidth.
Write $d_{\varphi} = ||\theta_{j} - \varphi||$, and $F_{\iter}(\ell)$ for the probability that two independent draws from $\pi_{\iter}$ are closer together than $\ell$.
Almost all of the reference pairs are two independent draws from $\pi_{\iter}$, so the fraction of them that are closer together than $\theta_{j}$ and $\varphi$ estimates $F_{\iter}(d_{\varphi})$.
$F_{\iter}$ is one fixed increasing function of distance, the same wherever the start point is.
If the index has the right distribution, so does $d_{\varphi}$, so every score that depends only on distance, including the Gaussian score, has zero drift, and Proposition~1 gives independence (Corollary~2, Appendix~\ref{app:index}).

Ranking the jump only among the distances from $\theta_{j}$ to the other live points would also give an exact null, by Lemma~1(a), but not this guarantee.
The fraction of other live points closer to $\theta_{j}$ than $\varphi$ estimates $\pi_{\iter}\left(B(\theta_{j}, d_{\varphi})\right)$, the prior mass of the ball centred on the start point that reaches out to the new point.
For a fixed distance this mass depends on where the start point is, so that index measures distance in a unit that changes from place to place, and we have neither a proof nor a counterexample of its sufficiency on a general target.
The choice of reference pairs also matters for the null: the pairs must either include those containing $\theta_{j}$ or $\varphi$, as ours do, or share no point with each other, because the distances of overlapping pairs of the other live points alone are correlated and their index is not uniform.
With $N$ live points the index takes finitely many values, so a uniform index pins down the distribution of $F_{\iter}(d_{\varphi})$ only in the large-$N$ limit.
About $4/N$ of the reference pairs contain $\theta_{j}$ or $\varphi$, so the index is a function of distance alone only up to terms of order $1/N$; a random set of disjoint pairs of the other live points removes these terms, but gives only about $N/2$ reference distances rather than about $N^{2}/2$, and so resolves short distances much worse.

Moreover, a single summary of the index can fail even for a positive kernel.
Take $\pi$ uniform on the circle and a step with density $q(t) = 1 + 0.9\cos 4\pi t$ on $[-\tfrac{1}{2}, \tfrac{1}{2})$ (case F).
This kernel is symmetric with non-negative Fourier coefficients, so it is positive for every $n$.
On the uniform circle $F_{\iter}(d_{\varphi})$ is proportional to the separation $|t|$, so the mean index corresponds to the score $-|t|$.
Its Fourier coefficients are proportional to $[1 - (-1)^{m}]/m^{2}$, which vanish for every even $m$, so it is blind to features that vary twice per turn, which are exactly the ones this kernel correlates.
The mean index is therefore exactly that of a perfect sampler, even though the new point depends on the start.
In simulation (case F in Table~\ref{tab:sufficiency-checks}) the standardised mean index is $-0.4$, while the full index distribution (KS $p \approx 0$) and the log score ($T = +50$) both detect the dependence.
The full distribution of the index must therefore be tested, not only its mean.

\subsection{Proposals built from the other live points}\label{sec:ensemble}

Ensemble proposals, such as differential evolution, use the other live points to choose their steps, so the kernel is different at every iteration.
Proposition~2 (Appendix~\ref{app:prop2}) extends Proposition~1 to these proposals.
Holding the other live points fixed, a differential-evolution move is a reversible MCMC kernel, so Proposition~1 applies.
A kernel that leaves the target invariant cannot make the new point depend on the other live points without also making it depend on the start point.
So a zero drift guarantees independence from the whole live set.
This requires the proposal set (the pool of points the difference vectors are drawn from) to exclude $\theta_{j}$, the live set to be held fixed during the chain, and the moves to be symmetric.
If the start point is in the proposal set, the kernel depends on the start point through the proposal as well as through where the chain begins, and the proposition does not apply.
For example, with $\gamma = 1$ the first step from $\theta_{j}$ along $\theta_{l} - \theta_{j}$ lands exactly on the live point $\theta_{l}$.
Tuning the proposal (for example its scale, or ellipsoids fit to the live points) on a set that contains $\theta_{j}$ similarly introduces an $O(1/N)$ dependence on the start point that the proposition does not cover.

The distance insertion index needs one further step.
Its null distribution is still exact, but when the proposal uses the other live points, those points are no longer independent of the new point if the sampler is imperfect, so the fraction of reference pairs closer together than $\theta_{j}$ and $\varphi$ no longer estimates $F_{\iter}(d_{\varphi})$.
We recover the guarantee by splitting the other live points at random, before running the chain, into a proposal set ${\cal P}_{\iter}$, which the chain may use, and a test set ${\cal T}_{\iter}$, which it may not.
Given the proposal set, the kernel is a fixed reversible kernel and the test set is a set of independent draws from $\pi_{\iter}$, independent of $\theta_{j}$ and $\varphi$, so the index computed from the $|{\cal T}_{\iter}| + 2$ points of $\{\theta_{j}, \varphi\} \cup {\cal T}_{\iter}$ is covered by Corollary~2.
The cost is that the proposal and the index each use only part of the live set; the score test does not need the split.
In practice, we don't find that the split makes a meaningful difference to the test and so we do not use it in our simulations unless stated otherwise.

\subsection{Whole runs}\label{sec:whole-run}

So far we have considered a single iteration whose live points are correctly distributed.
Corollary~1 (Appendix~\ref{app:cor1}) extends this to a whole run.
Start from a correct initial draw and assume every iteration satisfies the conditions above; the first iteration that goes wrong is guaranteed to show a positive drift.
After that iteration the live points are no longer correctly distributed, so the other live points are no longer draws from $\pi_{\iter}$, and later drifts are not guaranteed to be positive.
The test should therefore be applied cumulatively or over running windows, rather than only as a single average over the whole run.

\subsection{Conditions on the sampler}\label{sec:implementation}

The assumptions that Propositions~1 and~2 make about the sampler translate into a short list of rules for implementations, which we summarise as CRISP.

\begin{itemize}
    \item[(C)] \emph{Current start.}
    Start each chain from one of the $N - 1$ surviving live points, chosen uniformly at random, and run it with the current likelihood threshold.
    \item[(R)] \emph{Reversible steps.}
    Each step must leave $\pi_{\iter}$ invariant and satisfy detailed balance, for example a symmetric proposal accepted if and only if it lies inside the prior bounds and above the likelihood threshold.
    \item[(I)] \emph{Independent proposal.}
    The proposal must not depend on the start point, other than through where the chain begins, and must not be updated during the chain.
    For example, choosing the proposal ellipsoid as one that contains $\theta_{j}$ makes the kernel a function of the start point and breaks reversibility: points in small ellipsoids are paired with small proposals, so the chain does not satisfy detailed balance.
    Ensemble proposals, and any tuning of the proposal such as its scale or ellipsoids fit to the live points, must use the other live points only, with the live set held fixed during the chain and a symmetric move distribution.
    \item[(S)] \emph{Set length.}
    Do not stop the chain on a path-dependent rule.
    Stopping rules such as ``run until $n_{\rm accept}$ proposals are accepted'' return the state of the chain after a path-dependent number of steps $\tau$, which in general does not leave $\pi_{\iter}$ invariant, and a zero drift then guarantees nothing.
    \item[(P)] \emph{Positive kernel.}
    Run a reversible chain for an even number of steps, or an even number drawn independently of the chain.
    Alternatively, use a sampler known to be positive at every chain length, such as hit-and-run or a Metropolis random walk with a Gaussian proposal.
\end{itemize}

\paragraph{What the test guarantees.}\label{sec:what-certified}
Propositions~1 and~2 concern the expected drift at a single iteration, and they assume that the sampler is CRISP;
the live points are independent draws from the constrained prior going into the iteration;
and the score satisfies conditions (ii) and (iii) of Proposition~1.
Under these assumptions, a zero drift at every iteration is equivalent to ${\cal H}_{0}$ at every iteration, which is necessary and sufficient for the i.i.d.\ live-point property that the standard nested sampling error analysis assumes.
A finite run can only detect drifts large enough to stand out over the number of iterations available.
Independence is not strictly necessary for correct evidence estimates in every algorithm: \citet{Salomone2018} construct a sequential Monte Carlo variant of nested sampling whose estimates are unbiased without it.
The likelihood insertion index test of~\citet{Fowlie2020} checks the distribution of the new points' likelihoods directly, so the two tests are complementary and we recommend running both.

\section{The test in practice}\label{sec:practice}

\subsection{Choice of score}\label{sec:choice-of-score}

Proposition~1 applies to any score satisfying conditions (ii) and (iii) of Appendix~\ref{app:prop1}, under the same condition on the sampler.
We consider three, each a decreasing function of distance.
\begin{itemize}
    \item \emph{Gaussian} (Eq.~\ref{eq:score-gaussian}).
    It is bounded, so condition (iii) always holds, including for chains that return their start point; this is the score on which we base the test.
    It needs a bandwidth $h$.
    \item \emph{Energy distance} (Eq.~\ref{eq:score-energy}).
    It needs no bandwidth and is finite at $x = y$, so it is bounded on a bounded parameter space and condition (iii) also holds.
    \item \emph{Log distance} (Eq.~\ref{eq:score-log}).
    It is scale-free: rescaling all distances by a constant adds the same constant to every score, which cancels in Eq.~\eqref{eq:drift}, so no bandwidth is needed, and its drift has a direct interpretation (Section~\ref{sec:drift-size}).
    However, it diverges if the chain returns its start point exactly.
    Any Metropolis chain of finite length rejects every proposal with positive probability, so for practical samplers $\Delta^{\log}_{\iter} = +\infty$ and condition (iii) fails.
    We therefore use the log score only on iterations in which the chain moved, to measure the size of any dependence.
    Leaving out those iterations conditions on an event whose probability depends on the start point, so this use is not covered by Proposition~1.
\end{itemize}
We scale each coordinate by its standard deviation over the new live points ${\cal S}_{\iter}$ and set the Gaussian bandwidth $h$ to the median distance between pairs of these points.
Because both treat the new point and the other live points identically, Lemma~1 still holds exactly, and because both use all the points rather than only their distances from $\theta_{j}$, they settle to fixed values as $N$ grows, so the score approaches the fixed form that Proposition~1 assumes.

\subsection{A calibrated test}\label{sec:calibrated-test}

Define the centred score and its conditional null variance
\begin{align}
    c_{\iter} &= k(\theta_{j}, \varphi) - \overline{k}_{\iter},
    \qquad
    \overline{k}_{\iter} = \frac{1}{N-1}\sum_{y \in {\cal S}_{\iter}} k(\theta_{j}, y), \nonumber\\
    v_{\iter} &= \frac{1}{N-1}\sum_{y \in {\cal S}_{\iter}} \left(k(\theta_{j}, y) - \overline{k}_{\iter}\right)^{2}.
\end{align}
Under ${\cal H}_{0}$, $\varphi$ is a uniformly random member of ${\cal S}_{\iter}$ given $\theta_{j}$ and the unordered set (Lemma~1), so $\langle c_{\iter} \rangle = 0$ and ${\rm Var}[c_{\iter} \,|\, \theta_{j}, {\cal S}_{\iter}] = v_{\iter}$ exactly.
Over a window ${\cal W}$ of iterations we form
\begin{equation}\label{eq:t-window}
    T_{\cal W} = \frac{\sum_{\iter \in {\cal W}} c_{\iter}}{\sqrt{\sum_{\iter \in {\cal W}} v_{\iter}}}.
\end{equation}
The single-iteration statements above are exact, but $T_{\cal W}$ is only approximately standard normal under ${\cal H}_{0}$.
Consecutive iterations share most of their live points, and $c_{\iter}$ does not have zero mean conditional on the earlier iterations, so the terms are not exactly independent.

Lemma~1 holds whatever the kernel, so a large negative $T_{\cal W}$ rejects ${\cal H}_{0}$ just as validly as a large positive one.
Under the conditions of Proposition~1 the first failing iteration has a positive drift, but a negative value can arise from a kernel that overshoots (example D) or after an earlier failure (Corollary~1), which is why we monitor running windows rather than only the whole run (Section~\ref{sec:whole-run}).
We therefore use a two-sided test, rejecting at level $\alpha$ when $|T_{\cal W}| > \Phi^{-1}(1 - \alpha/2)$, for example $|T_{\cal W}| > 2.58$ for $\alpha = 0.01$.

\subsection{Testing several length scales}\label{sec:multi-scale}

A single Gaussian score gives little weight to dependence on scales much shorter than its bandwidth (Eq.~\eqref{eq:quantitative}), so we also run the test with a bank of bandwidths.
For bandwidth $b$ we use the distance from $\theta_{j}$ to its $r_{b}$-th nearest point of ${\cal S}_{\iter}$, for $r_{b} = 1, 2, 4, \dots$ up to $(N - 1)/2$, together with the median pairwise distance.
These bandwidths follow the spacing of the live points as the constrained prior shrinks, and they depend on ${\cal S}_{\iter}$ only as a set, so Lemma~1 holds for each score.
We compute $T_{{\cal W}, b}$ for each bandwidth and use $\max_{b} |T_{{\cal W}, b}|$ as the test statistic.
The statistics for neighbouring bandwidths are strongly correlated, so a Bonferroni correction would be conservative.
Instead we calibrate the maximum with Lemma~1: under ${\cal H}_{0}$ the new point is a uniformly random member of ${\cal S}_{\iter}$, so at each iteration we replace $\varphi$ by a randomly chosen member of ${\cal S}_{\iter}$, recompute every $T_{{\cal W}, b}$, repeat this $B$ times, and take the $p$-value to be the fraction of the resulting maxima that reach the observed one.
Like $T_{\cal W}$, this treats iterations as independent.
With the bandwidths above, $p < 0.01$ corresponds to $\max_{b} |T_{{\cal W}, b}| \approx 3.0$, compared with 2.58 for a single score.
Combining kernel tests over several bandwidths in this way is common in two-sample testing~\citep[e.g.,][]{Schrab2023}.
The bandwidths set by the nearest few points depend on $\varphi$ when it is among them, so those scores are not of the fixed form that Proposition~1 assumes; the bank includes the median bandwidth, so passing the multi-scale test includes passing the test of Section~\ref{sec:calibrated-test}.

\subsection{Size of the drift and its uncertainty}\label{sec:drift-size}

$T_{\cal W}$ is already standardised, but it only says whether there is a drift, not how large it is, and with enough iterations even a negligible drift gives a large $T_{\cal W}$.
We therefore also report the window-averaged drift and its standard error,
\begin{align}\label{eq:drift-estimate}
    \hat{\Delta}_{\cal W} &= \frac{N-1}{N-2}\,\bar{c}_{\cal W},
    \qquad
    \bar{c}_{\cal W} = \frac{1}{|{\cal W}|}\sum_{\iter \in {\cal W}} c_{\iter}, \nonumber\\
    \hat{\sigma}_{\cal W} &= \frac{N-1}{N-2}\left[\frac{1}{|{\cal W}|\left(|{\cal W}| - 1\right)}\sum_{\iter \in {\cal W}} \left(c_{\iter} - \bar{c}_{\cal W}\right)^{2}\right]^{1/2}.
\end{align}
The factor $(N-1)/(N-2)$ corrects for $\varphi$ being included in $\overline{k}_{\iter}$, so that $\hat{\Delta}_{\cal W}$ estimates the average of $\Delta^{k}_{\iter}$ over the window.
Unlike $v_{\iter}$, which is the variance only if the sampler is perfect, $\hat{\sigma}_{\cal W}$ uses the observed spread of the $c_{\iter}$, so it remains valid when there is a drift.
Like $T_{\cal W}$, it treats iterations as independent; if the $c_{\iter}$ are noticeably correlated, $\hat{\sigma}_{\cal W}$ should instead be computed from the means of contiguous sub-windows (batch means).

For the log score, the drift has a direct interpretation.
Since $\Delta^{\log}_{\iter} = \langle \log||\theta_{j} - \theta_{l}|| \rangle - \langle \log||\theta_{j} - \varphi|| \rangle$, $\exp(-\Delta^{\log}_{\iter})$ is the ratio of the distance from the start to a new point to the distance to an independent live point, in geometric mean.
For example, the random walk with $n = 10$ in Table~\ref{tab:sufficiency-checks} has $\hat{\Delta}_{\log} = 0.209 \pm 0.003$, and $e^{-0.209} = 0.81$, so its new points are about 19 percent closer to the start than independent live points are.

\subsection{Chains that never move}\label{sec:never-move}

If a chain accepts no proposals then $\varphi = \theta_{j}$.
For a continuous $\pi_{\iter}$, ${\rm Pr}(\varphi = \theta_{j}) = 0$ under ${\cal H}_{0}$, so a single such iteration rejects ${\cal H}_{0}$ with $p = 0$ exactly, whichever score is used.
We therefore report the number of these iterations as a separate, exact test.
These iterations are left out of the log-score statistics to avoid the divergences.
Repeated points also affect the evidence estimate directly.
If the chain is equally likely to not move regardless of the start point, there is no systematic bias in the evidence estimate or posterior samples, just an increased variance.
However, typically the chain is more likely to not accept any proposed points in specific regions of the space.
For example, small modes that are separated from the bulk of the live points.
In this case, the live points (and posterior samples) will be over concentrated in those regions, and the evidence estimate will be biased.
In addition, the live set is no longer a set of independent draws, so proposals that use the live points are affected as well (Section~\ref{sec:whole-run}).

\subsection{Summary of the procedure}\label{sec:recipe}

\begin{figure*}
\centering
\begin{tikzpicture}[
    font=\footnotesize,
    q/.style={draw, rounded corners, align=center, text width=4.2cm, inner sep=3pt},
    o/.style={draw, align=left, text width=10.5cm, inner sep=3pt},
    arr/.style={-{Stealth[length=2mm]}},
    lab/.style={font=\scriptsize, inner sep=1pt}
]
\node[q] (q1) {Did any chain never move?};
\node[o, anchor=north west] (o1) at ($(q1.north east) + (8mm, 0)$)
    {\emph{Fail.} The run contains repeated points (Section~\ref{sec:never-move}).};

\node[q, anchor=north] (q2) at ($(q1.south |- o1.south) + (0, -5mm)$)
    {Likelihood or distance insertion index $p < 0.01$?};
\node[o, anchor=north west] (o2) at ($(q2.north east) + (8mm, 0)$)
    {\emph{Fail.}\\[2pt]
    Likelihood: the new points do not have the right distribution of likelihoods.\\[2pt]
    Distance: the distances from the start points to the new points are not ranked uniformly among the distances between pairs of live points, so the new points depend on their start.};

\node[q, anchor=north] (q3) at ($(q2.south |- o2.south) + (0, -5mm)$)
    {$|T_{\cal W}| > 2.58$ over the whole run, or in more than about one window in a hundred?};
\node[o, anchor=north west] (o3) at ($(q3.north east) + (8mm, 0)$)
    {\emph{Fail.} The first window that fails shows where the problem began.\\[2pt]
    $T_{\cal W} > 0$: new points are too close to their start; the chains are too short or the proposal is poorly matched.\\[2pt]
    $T_{\cal W} < 0$: new points are too far from their start; the chain overshoots, or an earlier iteration failed.\\[2pt]
    $e^{-\hat{\Delta}_{\log}}$ is the ratio of the distance to the new point to that to an independent live point.};

\node[q, anchor=north] (q4) at ($(q3.south |- o3.south) + (0, -5mm)$)
    {Multi-scale $p < 0.01$?};
\node[o, anchor=north west] (o4) at ($(q4.north east) + (8mm, 0)$)
    {\emph{Fail.} The dependence is on scales shorter than the typical spacing of the live points, for example within modes.};

\node[o, anchor=north west, text width=15.5cm + 6pt] (pass) at ($(q4.west |- o4.south) + (0, -5mm)$)
    {\emph{Pass.} No detectable dependence on the scales the scores resolve, under the conditions of Section~\ref{sec:what-certified}.};

\foreach \i in {1, 2, 3, 4} {
    \draw[arr] (q\i.east) -- node[lab, above] {yes} (q\i.east -| o\i.west);
}
\draw[arr] (q1.south) -- node[lab, right] {no} (q2.north);
\draw[arr] (q2.south) -- node[lab, right] {no} (q3.north);
\draw[arr] (q3.south) -- node[lab, right] {no} (q4.north);
\draw[arr] (q4.south) -- node[lab, right] {no} (q4.south |- pass.north);
\end{tikzpicture}
\caption{How to read the output of Algorithm~\ref{alg:test}. Every test uses the level $p = 0.01$; a failure at any step is a failure of the run.}
\label{fig:flowchart}
\end{figure*}
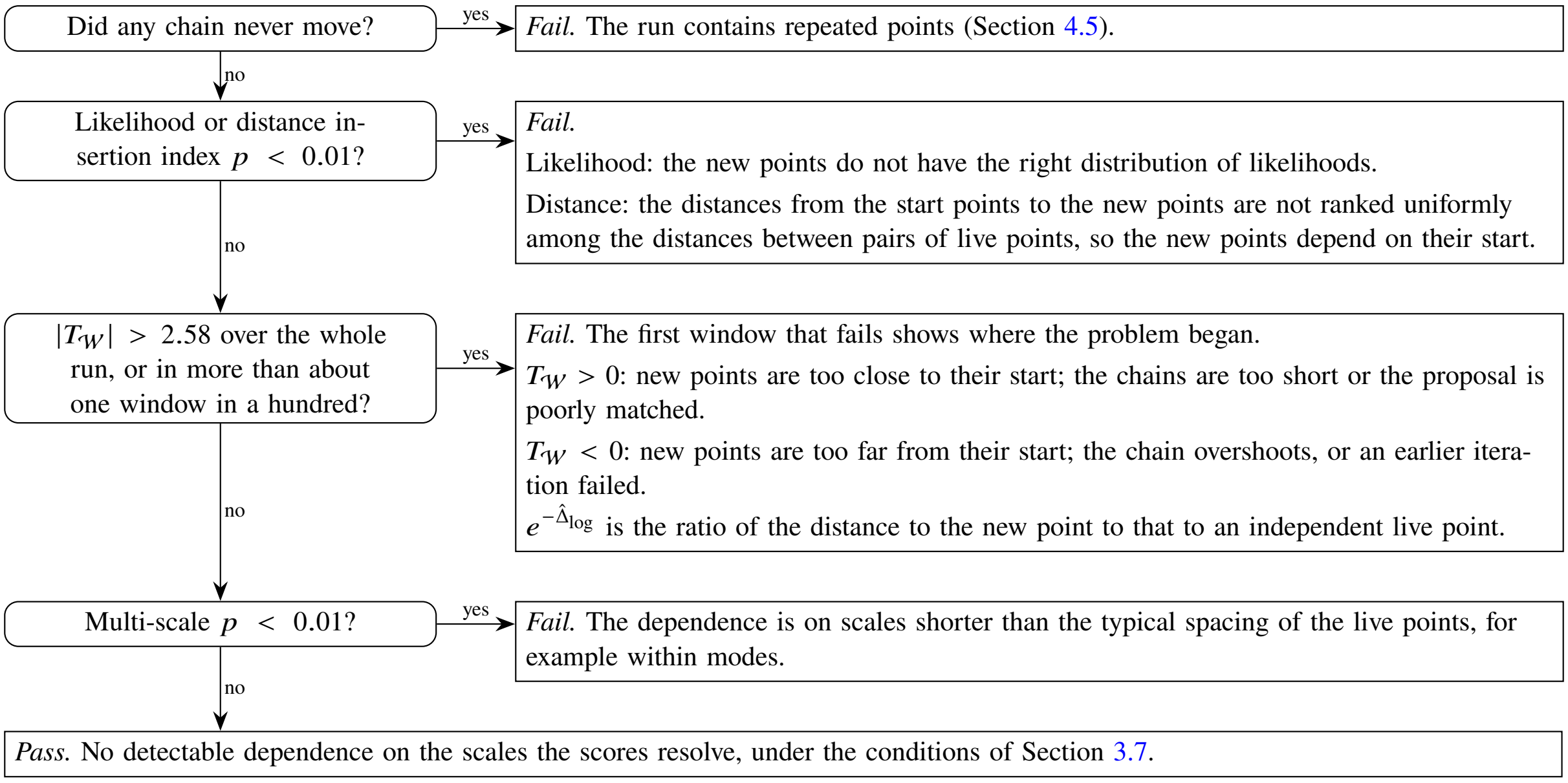

Algorithm~\ref{alg:test} collects the steps above into a single procedure, and Fig.~\ref{fig:flowchart} shows how to read its output.
The test needs only the start point and new point of each chain and the other live points at each iteration.
A sampler that records the live points at each iteration and the start and end point of each chain therefore allows the test to be run after the sampler has finished.

\begin{algorithm}
\caption{The score test for one nested sampling run.}\label{alg:test}
\begin{algorithmic}[1]
\Require at each iteration $\iter$: the start point $\theta_{j}$, the new point $\varphi$ and the other live points ${\cal C}_{\iter}$, and the test set ${\cal T}_{\iter} \subseteq {\cal C}_{\iter}$ of points the chain did not use (${\cal T}_{\iter} = {\cal C}_{\iter}$ unless the proposal uses the other live points; Section~\ref{sec:ensemble})
\For{each iteration $\iter$}
    \If{$\varphi = \theta_{j}$}
        \State count a chain that never moved (Section~\ref{sec:never-move})
    \EndIf
    \State ${\cal S}_{\iter} \gets {\cal C}_{\iter} \cup \{\varphi\}$
    \State scale each parameter by its standard deviation over $\{\theta_{j}\} \cup {\cal S}_{\iter}$
    \State $d_{y} \gets ||\theta_{j} - y||$ for each $y \in {\cal S}_{\iter}$
    \State $h \gets$ median distance between pairs of points of $\{\theta_{j}\} \cup {\cal S}_{\iter}$, and $k_{y} \gets e^{-d_{y}^{2}/2h^{2}}$ \label{alg:score}
    \State $c_{\iter} \gets k_{\varphi} - {}$mean of the $k_{y}$
    \State $v_{\iter} \gets$ variance of the $k_{y}$ (dividing by $N - 1$) \label{alg:variance}
    \For{$r = 1, 2, 4, \dots, (N - 1)/2$}
        \State repeat lines~\ref{alg:score}--\ref{alg:variance} with $h$ the distance to the $r$-th nearest point of ${\cal S}_{\iter}$
    \EndFor
    \If{the chain moved}
        \State repeat lines~\ref{alg:score}--\ref{alg:variance} with $k_{y} = -\log d_{y}$
    \EndIf
    \State $I_{\iter} \gets$ number of the $N - 1$ surviving live points with likelihood below ${\cal L}(\varphi)$
    \State $R_{\iter} \gets$ number of pairs of points of $\{\theta_{j}, \varphi\} \cup {\cal T}_{\iter}$, other than $(\theta_{j}, \varphi)$, that are closer together than $\theta_{j}$ and $\varphi$
\EndFor
\For{each window ${\cal W}$ of $N$ consecutive iterations, and for the whole run}
    \State $T_{\cal W} \gets \sum_{\iter \in {\cal W}} c_{\iter} \big/ \big(\sum_{\iter \in {\cal W}} v_{\iter}\big)^{1/2}$ (Eq.~\eqref{eq:t-window})
    \State $\hat{\Delta}_{\log} \pm \hat{\sigma}$ from the log scores (Eq.~\eqref{eq:drift-estimate})
    \State $T_{{\cal W}, b}$ for each bandwidth $b$, and $M_{\cal W} \gets \max_{b} |T_{{\cal W}, b}|$
    \State $p$-value of $M_{\cal W}$: recompute it $B$ times with $\varphi$ replaced at each iteration by a random member of ${\cal S}_{\iter}$
\EndFor
\State KS test of the $I_{\iter}$ against the uniform distribution on $\{0, \dots, N - 1\}$~\citep{Fowlie2020}
\State KS test of the $R_{\iter}$ against the uniform distribution on $\{0, \dots, N_{\cal T}(N_{\cal T} - 1)/2 - 1\}$, where $N_{\cal T} = |{\cal T}_{\iter}| + 2$ (Section~\ref{sec:special-cases})
\end{algorithmic}
\end{algorithm}

\section{Numerical experiments}\label{sec:experiments}

We apply the tests in three settings.
Single-iteration simulations isolate the behaviour of each test for kernels whose properties we control exactly, including the counterexamples of Section~\ref{sec:counterexamples}.
Full nested sampling runs on five-dimensional Gaussian targets with known evidence then show how the test behaves when failures compound across iterations, using random-walk and differential-evolution proposals.
Finally, full runs on a circular comb of identical modes, with a kernel that depends on its start point only on short length scales, show when the multi-scale test of Section~\ref{sec:multi-scale} is needed.

\subsection{Single-iteration checks}\label{sec:numerical-checks}

\paragraph{Method.}
Each replicate simulates one replacement step with $N = 100$ live points.
We draw the start point $\theta_{j}$ and the $N - 2 = 98$ other live points independently from the target, so the live points are exactly correctly distributed, and then draw the new point from the kernel under test, $\varphi \sim p_{n}(\varphi \,|\, \theta_{j})$.
We use $2 \times 10^{4}$ independent replicates per case, except case F, which uses $4 \times 10^{4}$.
The cases are:
\begin{itemize}
    \item \emph{Cases A--D:} the counterexamples of Section~\ref{sec:counterexamples}. The circle (circumference one) and torus are embedded in $\mathbb{R}^{2}$ and $\mathbb{R}^{4}$, mapping each angle $u$ (in turns) to $(\cos 2\pi u, \sin 2\pi u)/2\pi$. For (D), the two modes are two-dimensional Gaussians with standard deviation $0.3$ centred at $(\pm 3, 0)$, and the kernel draws a fresh point from the mode it selects;
    \item \emph{Case E:} a uniform target in the unit ball in five dimensions, with a Metropolis random walk using an isotropic Gaussian proposal of standard deviation $0.3$; proposals outside the ball are rejected;
    \item \emph{Case F:} the positive circle kernel with step density $1 + 0.9\cos 4\pi t$ of Section~\ref{sec:rank-only}.
\end{itemize}
Distances are Euclidean (chordal for the circle and torus).
For each replicate we compute the centred score $c$ and its null variance $v$ (Section~\ref{sec:calibrated-test}) for the log score and for a Gaussian score with a fixed bandwidth ($h = 0.1$ for the circle and torus, $1$ for the bimodal target and $0.5$ for the ball).
Treating the replicates as the window, we report $T$ and $\hat{\Delta}_{\log} \pm \hat{\sigma}$ from Eqs~\eqref{eq:t-window} and~\eqref{eq:drift-estimate}.
We also report the Kolmogorov--Smirnov $p$-value of the distance insertion indices against the discrete uniform distribution on $\{0, \dots, N(N - 1)/2 - 1\}$, with the indices randomised within each integer bin to make the distribution continuous.
Replicates in which the chain returned its start point exactly (which only occurs in case E) are counted separately (Section~\ref{sec:never-move}); they are excluded from the log-score statistics, where they are infinite, and included in the Gaussian-score statistics.

\paragraph{Results.}
Table~\ref{tab:sufficiency-checks} shows the results, which match the analysis of Section~\ref{sec:sufficiency}.
Examples (A) and (B), which are strongly dependent, pass every distance-based test.
Example (C) passes the log-score test at $n = 1$ but is detected at $n = 2$.
Example (D) at $p = 0.9$ gives a strongly negative statistic at $n = 1$, which the two-sided test rejects, and a positive one at $n = 2$.
The random walk inside the ball is detected until the chain mixes.
Case F, the positive kernel whose mean insertion index is exactly correct, is detected by the tests based on both scores.

\begin{table*}
    \centering
    \caption{
        Single-iteration checks. ``Repeats'' counts replicates in which the chain returned its start point;
        these are excluded from the log-score statistics and included in the Gaussian-score statistics.
        $\hat{\Delta}_{\log}$ is the drift estimate of Eq.~\eqref{eq:drift-estimate} with its standard error for $k = -\log||\cdot||$. $T$ is the standardised statistic of Eq.~\eqref{eq:t-window} (approximately standard normal if the sampler is perfect; two-sided) for the log and Gaussian scores.
        The final column is the KS $p$-value of the distance insertion indices (Section~\ref{sec:special-cases}).
        All cases use $2\times10^{4}$ replicates except F, which uses $4\times10^{4}$.
        Cases A--F are described in Section~\ref{sec:numerical-checks}; case D uses $p = 0.9$, and $n$ is the number of steps.
        Bold entries indicate a failure: any repeats, a drift more than 2.58 standard errors from zero, $|T| > 2.58$, or a KS $p$-value below 0.01.
    }
    \label{tab:sufficiency-checks}
    \begin{tabular}{llllrrrrr}
        \hline
        Case & Target & Kernel & $n$ & Repeats & $\hat{\Delta}_{\log}$ & $T_{\log}$ & $T_{\rm Gaussian}$ & rank $p$ \\
        \hline
        A & circle & one-sided & $1$ & 0 & $+0.002 \pm 0.006$ & $+0.3$ & $+0.4$ & $0.90$ \\
        B & torus & same-sign & $1$ & 0 & $+0.002 \pm 0.003$ & $+0.7$ & $+0.6$ & $0.73$ \\
        B & torus & same-sign & $2$ & 0 & {\boldmath$+0.043 \pm 0.004$} & {\boldmath$+14.2$} & {\boldmath$+21.5$} & {\boldmath$10^{-64}$} \\
        C & circle & symmetric & $1$ & 0 & $-0.007 \pm 0.006$ & $-1.1$ & $-2.1$ & {\boldmath$<10^{-300}$} \\
        C & circle & symmetric & $2$ & 0 & {\boldmath$+0.051 \pm 0.007$} & {\boldmath$+8.0$} & {\boldmath$+9.2$} & {\boldmath$10^{-18}$} \\
        D & bimodal & mode switch & $1$ & 0 & {\boldmath$-1.034 \pm 0.006$} & {\boldmath$-106.5$} & {\boldmath$-110.0$} & {\boldmath$<10^{-300}$} \\
        D & bimodal & mode switch & $2$ & 0 & {\boldmath$+0.821 \pm 0.008$} & {\boldmath$+84.5$} & {\boldmath$+87.1$} & {\boldmath$<10^{-300}$} \\
        E & five-ball & random walk & $10$ & {\textbf{216}} & {\boldmath$+0.209 \pm 0.003$} & {\boldmath$+98.6$} & {\boldmath$+106.1$} & {\boldmath$<10^{-300}$} \\
        E & five-ball & random walk & $50$ & 0 & $+0.000 \pm 0.002$ & $+0.0$ & $+0.3$ & $0.68$ \\
        F & circle & positive & $1$ & 0 & {\boldmath$+0.228 \pm 0.006$} & {\boldmath$+49.9$} & {\boldmath$+57.2$} & {\boldmath$<10^{-300}$} \\
        \hline
    \end{tabular}
\end{table*}

\subsection{Five-dimensional Gaussians}\label{sec:full-runs}

\paragraph{Sampler.}
We implemented a minimal nested sampler so that every detail of the replacement step is under our control.
The prior is uniform on the unit hypercube in $D = 5$ dimensions, and we use $N = 250$ live points.
We use three proposals that satisfy the CRISP condition:
\begin{itemize}
    \item \emph{Exact}: an independent draw from the analytically known constrained prior.
    \item \emph{Random walk} (RW): a Gaussian step with standard deviation in each dimension $2.38/\sqrt{D}$ times that of the other live points.
    \item \emph{Differential evolution} (DE): following the ensemble proposal of the {\tt dynesty}~\citep{Speagle2020} sampler in {\tt Bilby}~\citep{Ashton2019}, a step $\gamma(\theta_{a} - \theta_{b})$ for two distinct points $\theta_{a}$ and $\theta_{b}$ of ${\cal C}_{\iter}$ drawn at random, with $\gamma = 1$ with probability one half, allowing jumps between modes, and otherwise $\gamma = (2.38/\sqrt{2D})\,g$ with $g$ drawn from a gamma distribution with shape 4 and scale $1/4$.
\end{itemize}
For the last two we use chain lengths $n = 2, 8, 32$ and $128$.
Both use the other live points, but not the start point, so Proposition~2 therefore applies.
The quoted uncertainty on $\ln {\cal Z}$ is $\sqrt{H/N}$.

\paragraph{Targets.}
Each target is normalised so that the true log evidence is zero, with negligible truncation by the cube:
a unimodal Gaussian at the centre of the cube with standard deviation $0.01$;
a correlated Gaussian with standard deviation $0.02$ in each dimension and correlation coefficient $0.95$ between every pair of dimensions;
and an equal-weight mixture of two Gaussians with standard deviation $0.02$, centred at $0.3$ and $0.7$ in the first dimension.
For each target we perform eight runs with the exact sampler and eight with each MCMC proposal and chain length, 216 runs in total; each run takes between about 5000 and 11\,000 iterations.

\begin{figure*}
    \centering
    \includegraphics[width=\linewidth]{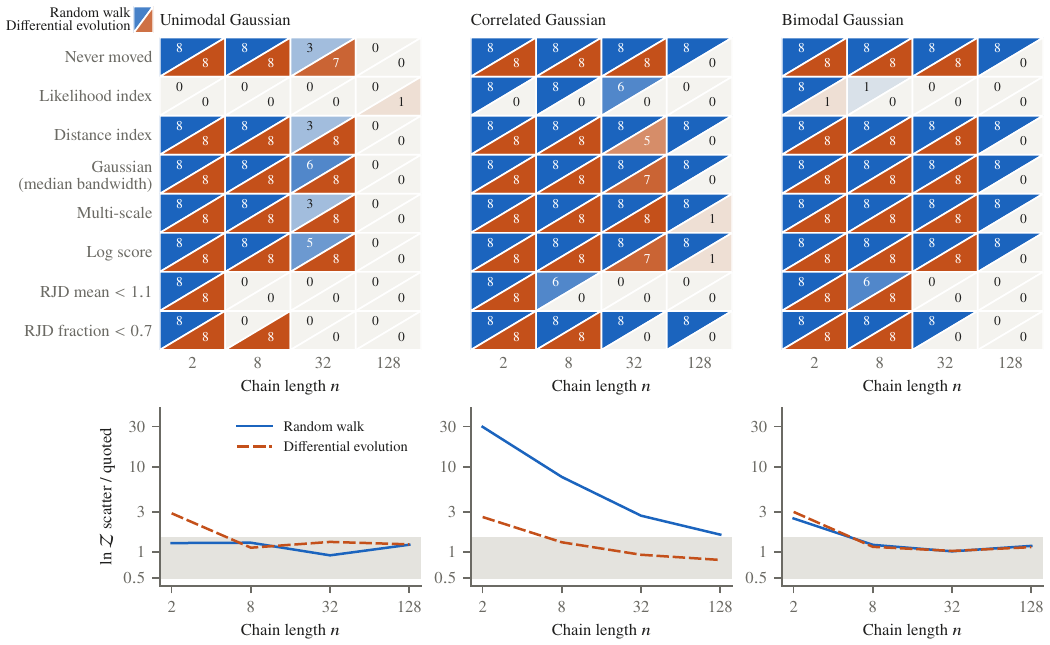}
    \caption{
        Whole-run results for the toy targets ($N = 250$, $D = 5$, eight runs for each target, proposal and chain length $n$).
        Top: the number of the eight runs that each test flags.
        Each cell is split into two triangles, for the random walk (upper left, blue) and differential evolution (lower right, orange).
        ``Never moved'' flags a run in which any chain returned its start point;
        the likelihood insertion index, distance insertion index, Gaussian-score, multi-scale and log-score tests flag a run at the $p < 0.01$ level over the whole run, with the two-sided test $|T| > 2.58$ for the scores;
        and the two rows for the relative jump distance (RJD) of \citet{Buchner2024} flag a run whose geometric mean is below 1.1 and one whose fraction of jumps with RJD $> 1$ is below 0.7.
        The exact sampler is flagged by no test in any run.
        Bottom: the standard deviation of $\ln {\cal Z}$ over the eight runs divided by the mean quoted uncertainty $\sqrt{H/N}$.
        The grey band is the central 95 percent range of this ratio for eight runs whose quoted uncertainty is correct.
    }
    \label{fig:toy-tests}
\end{figure*}

\begin{figure*}
    \centering
    \includegraphics[width=\linewidth]{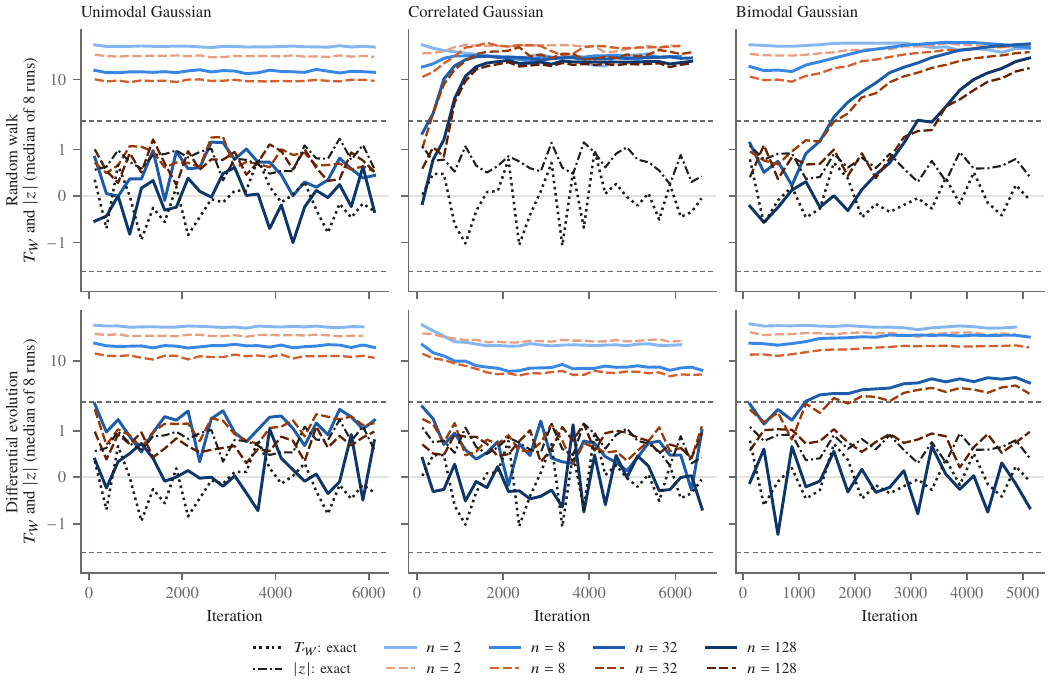}
    \caption{
        $T_{\cal W}$ for the Gaussian score and the distance insertion index in windows of $N = 250$ iterations for each toy target (columns), proposal (rows) and chain length (median over eight runs).
        The black curves are the exact reference sampler and the grey dashed lines mark $\pm 2.58$,
        the two-sided $p = 0.01$ level for a single window.
        For the distance insertion index, we use $|z| = \Phi^{-1}(1 - p/2)$.
    }
    \label{fig:toy-windows}
\end{figure*}

\paragraph{Diagnostics.}
At each iteration we compute the quantities in Algorithm~\ref{alg:test}, using $B = 1000$ relabellings for the multi-scale test, and, as in Fig.~\ref{fig:flowchart}, we count a run as failing a test when $p < 0.01$.
The log-score statistics also leave out iterations in which one of the other live points coincides with the start point, which can only happen after an earlier chain never moved and makes its log score infinite.
Both MCMC proposals use the other live points (the random walk to set its scale), and we compute the distance insertion index from all of them for simplicity of implementation, without the split of Section~\ref{sec:ensemble}, so it is exactly calibrated but not covered by Corollary~2.
We verified that the results change minimally if we leave out the test points from the proposal.
For comparison we also compute the relative jump distance~\citep{Buchner2024}: the distance from $\theta_{j}$ to $\varphi$ after whitening by the covariance of the survivors, divided by the MLFriends radius.
The radius is the largest distance from a left-out survivor to its nearest neighbour among a bootstrap resample, over 30 bootstrap rounds, and is recomputed every 20 iterations.
We report both summaries used by \citet{Buchner2024}: the geometric mean over iterations in which the chain moved (iterations in which it did not would make the geometric mean zero), and the fraction of all iterations with RJD $> 1$, which they compare with thresholds of 1.1 and 0.7 respectively.
Fig.~\ref{fig:toy-tests} summarises the whole-run results and Fig.~\ref{fig:toy-windows} shows $T_{\cal W}$ in windows, together with the distance insertion index test in the same windows.

\paragraph{Calibration.}
For the exact sampler, no run fails the two-sided test on $T$ and $\hat{\Delta}_{\log}$ is consistent with zero.
Across the 586 windows of these runs, $T_{\cal W}$ for the Gaussian score has standard deviation 1.07 and 10 windows exceed 2.58 in magnitude, close to the 6 expected for a standard normal variable, although one window reaches $T_{\cal W} = 5.1$.
For the multi-scale test, 11 of the 586 windows have $p < 0.01$, and no exact run fails over the whole run.
The per-iteration calibration of Lemma~1 therefore carries over approximately to windows in full runs, even though consecutive windows share most of their live points.

\paragraph{Unimodal Gaussian.}
With $n = 2$ and $8$ every run fails the test for both proposals.
For the random walk, $\hat{\Delta}_{\log} = 0.41$ and $0.21$, so new points are closer to their start than independent live points by about 33 and 19 percent in geometric mean.
With $n = 32$ the drift is small for both proposals ($\hat{\Delta}_{\log} = 0.010$ and $0.024$), and the test detects it in six of eight random-walk runs and all eight DE runs; with $n = 128$ both pass.
On this simple target the random walk mixes faster than differential evolution, probably because the $\gamma = 1$ steps, which are as large as the spread of the live points, are often rejected.
The likelihood insertion index test flags none of the dependent runs.
For the random walk at $n = 8$ the relative jump distance passes both of its criteria (geometric mean 1.31, fraction 0.73), while for DE at $n = 8$ the fraction (0.63) falls below 0.7 although the geometric mean (1.17) passes; neither summary flags the runs at $n = 32$.
The mean error in the log evidence is within its run-to-run scatter.
With eight runs the scatter itself is uncertain by about 25 percent, and only DE at $n = 2$ (0.72) clearly exceeds the quoted uncertainty of 0.25.

\paragraph{Correlated Gaussian.}
The random-walk proposal scales each dimension independently and is poorly matched to the strongly correlated target, so many of its chains never move even at $n = 128$ (29 percent of iterations).
Every random-walk run fails at every chain length, with $\hat{\Delta}_{\log} \approx 0.4$ even at $n = 128$.
Here the dependence matters: the errors in the log evidence are far larger than quoted at $n = 2$ and $8$ (mean $-4.6$ and $-0.6$, with standard deviations of 8.3 and 2.1 between runs), and the scatter at $n = 32$ (0.72) clearly exceeds the quoted 0.27.
The likelihood insertion index test flags every random-walk run at $n \le 8$ and six of eight at $n = 32$, but none at $n = 128$.
There, the geometric-mean relative jump distance (1.43) also passes, but the fraction of jumps with RJD $> 1$ (0.61) does not, and the distance insertion index test, the score test and the count of chains that never moved all flag every run.
Differential evolution adapts to the correlation through the differences between live points.
It fails at $n \le 8$ and in seven of eight runs at $n = 32$ ($\hat{\Delta}_{\log} = 0.024$), passes at $n = 128$, and gives an evidence consistent with the truth with the expected scatter for $n \ge 32$.
At $n = 2$ the mean error in its log evidence is $+0.67$, with a standard error of $0.24$ over the eight runs, yet the likelihood insertion index test flags none of these runs.

\paragraph{Bimodal Gaussian.}
Every random-walk run fails at every chain length, including $n = 128$ ($\hat{\Delta}_{\log} = 0.066$).
Fig.~\ref{fig:toy-windows} shows that, for $n = 8$, $32$ and $128$, the windowed statistic rises during the run, later for longer chains.
For this target the likelihood level set separates into two disjoint regions after about 1400 iterations.
The random-walk step in the first dimension is set by the spread of the other live points, which spans both modes, so a chain can still jump directly between the modes; but as each mode's region shrinks such jumps are increasingly rejected, and new points increasingly stay in the mode of their start point.
Differential evolution can also cross between modes through its $\gamma = 1$ steps.
It still fails at $n = 32$ ($\hat{\Delta}_{\log} = 0.079$), with a windowed statistic that is elevated from early in the run and grows slowly, but passes at $n = 128$ ($\hat{\Delta}_{\log} = 0.001$).
By symmetry the random walk's dependence leaves the mode weights and the evidence essentially unaffected at $n \ge 8$ (posterior weight in the first mode $0.52 \pm 0.05$, $0.48 \pm 0.02$ and $0.50 \pm 0.02$ at $n = 8$, 32 and 128), consistent with independence not being strictly necessary for correct evidence estimates in every case (Section~\ref{sec:what-certified}); at $n = 2$ the mode weights scatter by $0.18$--$0.19$ for both proposals.
The likelihood insertion index test flags every random-walk run at $n = 2$, one of eight at $n = 8$, and almost none of the DE runs, and both relative jump distance summaries pass for the random walk at $n = 128$ and for DE at $n = 32$.

\paragraph{Summary.}
In these examples the score test is approximately calibrated when the sampler is exact, detects dependence on the start point that the likelihood insertion index test and the relative jump distance often miss, and through $\hat{\Delta}_{\log}$ distinguishes large failures from small ones.
It also distinguishes the two proposals: on the correlated and bimodal targets only differential evolution passes at $n = 128$.
The distance insertion index test agrees closely with the score test on every target here, but flags fewer runs where the dependence is weak: three of eight random-walk runs on the unimodal target at $n = 32$, against six, and five of eight differential-evolution runs on the correlated target at $n = 32$, against seven.
The multi-scale test also agrees with the Gaussian score on almost every row.
It flags fewer random-walk runs on the unimodal target at $n = 32$ (3 of 8, against 6), where the dependence is weak and the trials factor costs power, and more differential-evolution runs on the correlated target at $n = 32$ (8 of 8, against 7) and one run at $n = 128$.
These targets have no structure on short scales, so we do not expect the multi-scale test to gain much here; the next example shows a case where it does.
Whether a detected dependence biases the evidence depends on the problem: it does strongly for a poorly matched proposal on the correlated target, and not measurably for the symmetric bimodal target; for the unimodal target any effect is within the precision of eight runs.

\subsection{Circular comb}\label{sec:comb}

The toy targets above do not separate dependence on short and long scales, so we also use a target on which a positive kernel can be strongly dependent on a short scale only.
The prior is uniform on a circle of circumference one, embedded in $\mathbb{R}^{2}$ as in Section~\ref{sec:numerical-checks}, and the likelihood is ${\cal L}(\theta) = \exp(\kappa \cos 2\pi M \theta)$ with $\kappa = 50$.
This is a comb of $M$ identical, evenly spaced modes, and its evidence is the same for every $M$.
It is a one-dimensional analogue of the eggbox likelihood commonly used to test samplers on multimodal problems~\citep[e.g.,][]{Feroz2009}.
Writing $\theta = (m + \psi)/M$, with mode $m$ and position $\psi$ within the mode, the constrained prior is uniform on $|\psi| < a_{\iter}$ in every mode.
The \emph{sticky} kernel takes two steps of a Gaussian random walk in $\psi$ with standard deviation $0.05\, a_{\iter}$, reflected at $\pm a_{\iter}$, and then moves the point to a uniformly random mode.
The reflected walk is reversible, positive and always moves, and moving to a random mode is a projection, so the kernel is positive and Proposition~1 applies.
Within each mode the chain barely moves, so it damages the evidence in the same way for every $M$, but for $M > 1$ the distance from the start to the new point is set mostly by which mode the new point lands in.
The exact sampler instead draws $\psi$ uniformly from $(-a_{\iter}, a_{\iter})$.
We use $N = 100$ live points, 800 iterations per run and 400 runs for each value of $M \in [1, 300]$, compute every test over the whole run, and calibrate the multi-scale test with $B = 500$ relabellings.

\begin{figure}
    \centering
    \includegraphics[width=\columnwidth]{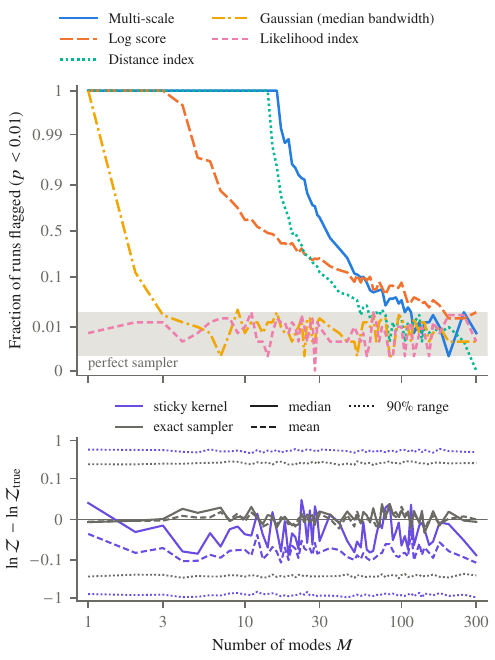}
    \caption{
        Nested sampling on a comb of $M$ identical modes ($N = 100$, 400 runs for each $M$).
        Top: fraction of runs with the sticky kernel that each test flags at $p < 0.01$ over the whole run, on a logit scale; fractions of 0 and 1 are drawn at the bottom and top of the axis.
        The grey band is the central 95 percent range of this fraction for a perfect sampler.
        Bottom: error in the log evidence for the sticky kernel and the exact sampler, showing the median (solid), mean (dashed) and 5th and 95th percentiles (dotted) over runs, on an axis that is linear within $\pm 0.03$ and logarithmic outside it.
    }
    \label{fig:comb}
\end{figure}

Fig.~\ref{fig:comb} shows the results.
Every test is calibrated for the exact sampler: averaged over all $M$ and all five tests, it flags 0.99 percent of runs at the $p < 0.01$ level.
The sticky kernel damages the evidence in the same way at every $M$.
The standard deviation of the error in $\ln {\cal Z}$ over runs is 0.38--0.46, compared with 0.14--0.17 for the exact sampler, which agrees with the quoted uncertainty $\sqrt{H/N} = 0.15$.
The errors are skewed towards low values, so that, averaged over $M$, the mean error is $-0.066 \pm 0.003$ while the median is $-0.02$.

For $M = 1$ every distance-based test detects the dependence.
The Gaussian score with the median bandwidth, which spans many modes, flags no more runs than expected by chance from $M = 3$.
The distance insertion index test flags every run up to $M = 14$, 47 percent at $M = 20$ and 12 percent at $M = 30$, and no more than expected by chance from about $M = 80$.
At $M = 20$ about $N^{2}/2M \approx 250$ of its reference pairs lie within a single mode, so it resolves the short distances on which this kernel's dependence lives.
The log score loses power gradually, flagging 36 percent of runs at $M = 20$ and 8 percent at $M = 100$, and more runs than the distance insertion index test from $M \approx 27$.
The multi-scale test flags every run up to $M = 16$, 65 percent at $M = 30$ and 5 percent at $M = 66$, and at least as many runs as the distance insertion index test wherever either test flags more runs than expected by chance.
At $M = 100$ there is about one live point per mode, and the multi-scale test flags 4 percent of runs; by $M = 200$ both it and the log score are at chance level.
The likelihood insertion index test and the count of chains that never moved flag no more runs than expected by chance at any $M$.

\section{Discussion}\label{sec:discussion}

We have shown that for a nested sampling algorithm that generates new points by running a Markov chain from an existing live point,
if the initial live points are correctly drawn from the prior and the sampler proposing new points is CRISP (Section~\ref{sec:implementation}),
suitable distance-based tests pass if and only if each new point is independent of its start.
To the best of our knowledge, no previous test for nested sampling has this property.
These tests can be performed as a post-processing step as long as the start and end points of each chain and the other live points at each iteration are recorded.
While our results are exact for each iteration, combining iterations is only approximate due to shared live points between iterations, and a dependence can be too small to detect.
For example, we cannot probe scales smaller than the typical separation of live points.
Samplers that do not meet these conditions, for example those that draw new points directly from a bounding region, or that run persistent chains that are not restarted from a current live point, are outside the scope of our results and require other diagnostics.

Our tests are closely related to existing diagnostics of nested sampling.
For example, the likelihood insertion index test of~\citet{Fowlie2020} relies on the same permutation-invariance argument, but it ignores the start point and so cannot guarantee independence.
The relative jump distance of~\citet{Buchner2024} compares the new point with the start point, but against a fixed reference scale rather than the other live points, so it has no exact null distribution and cannot guarantee independence.
In our toy problems, these tests can pass even when the new point is clearly dependent on its start, while our tests detect the dependence.

\section*{Acknowledgements}

We thank Sylvia Biscoveanu and Frederic Koehler for helpful discussions at various stages of this work.
This work made use of Claude Opus 5.5, a large language model developed by Anthropic, which assisted with the derivations, numerical experiments, and drafting of the text.

\bibliographystyle{mnras}
\bibliography{main}

\appendix
\section{Formal statements and proofs}\label{app:proofs}

This appendix collects the formal statements and proofs behind the results described in Sections~\ref{sec:framework} and~\ref{sec:sufficiency}.

\subsection{Setup}\label{app:setup}

We use the notation of Section~\ref{sec:setup}, except that we write the $n$-step transition as a kernel, $K^{n}_{\iter}(x, dy)$, the probability that a chain started at $x$ ends in the volume element $dy$.
Where a density exists, $K^{n}_{\iter}(x, dy) = p_{n}(y \,|\, x)\, dy$; the kernel notation also covers the non-zero probability that the chain stays at its start point.
Similarly, $\pi_{\iter}(dx)$ is the constrained-prior probability of $dx$.
The joint distribution of the start and end points, and the distribution they would have if $\varphi$ were an independent draw, are
\begin{equation}
    J_{\iter}(dx, dy) = \pi_{\iter}(dx) K^{n}_{\iter}(x, dy),
    \qquad
    P_{\iter} = \pi_{\iter} \otimes \pi_{\iter}.
\end{equation}
Because $K_{\iter}$ leaves $\pi_{\iter}$ invariant, both marginals of $J_{\iter}$ equal $\pi_{\iter}$ whenever the live points are correctly distributed.
The property we want to guarantee at each iteration is
\begin{equation}\label{eq:h0}
    {\cal H}_{0}: \quad K^{n}_{\iter}(x, \cdot) = \pi_{\iter} \text{ for } \pi_{\iter}\text{-almost every } x
    \iff J_{\iter} = P_{\iter}.
\end{equation}

If the kernel depends on the other live points, we write $K_{\iter, c}$, where $c$ denotes the other live points ${\cal C}_{\iter}$ and the dead point, and the property must hold for each value of $c$:
\begin{equation}\label{eq:h0-c}
    K^{n}_{\iter, c}(x, \cdot) = \pi_{\iter} \text{ for almost every } (x, c).
\end{equation}
Then $\varphi$ is independent of the start point and of the other live points jointly; requiring only the average over $c$ to equal $\pi_{\iter}$ would allow $\varphi$ to be independent of each separately but not of both together.

\paragraph{Why independence is the right target.}
Nested sampling only uses the live points as an unordered set.
At the next iteration it removes the lowest-likelihood point and chooses a new start point at random, without recording which point started which chain.
The new live set is therefore unchanged if we swap the labels of the start point and the new point, so its distribution depends only on the average of $J_{\iter}$ and $J^{\top}_{\iter}(dx, dy) = J_{\iter}(dy, dx)$, the distribution of the pair recorded as (new point, start point).
For a kernel that does not depend on the other live points, and with the $N - 1$ survivors i.i.d.\ from $\pi_{\iter}$, the new live set is i.i.d.\ from $\pi_{\iter}$ if and only if $\tfrac{1}{2}(J_{\iter} + J^{\top}_{\iter}) = P_{\iter}$.
If this holds, forgetting the labels leaves two independent draws.
Conversely, for any positive function $f$ the expectation of $\prod_{\theta} f(\theta)$ over the new live set is $(\mathbb{E}_{\pi_{\iter}} f)^{N - 2}\, \mathbb{E}_{J_{\iter}}[f(\theta_{j}) f(\varphi)]$, and this equals $(\mathbb{E}_{\pi_{\iter}} f)^{N}$ for every $f$ only if the averaged distribution is $P_{\iter}$.
A reversible chain looks the same run backwards, so $J_{\iter} = J^{\top}_{\iter}$ and the condition is exactly ${\cal H}_{0}$.
For a non-reversible kernel ${\cal H}_{0}$ is sufficient but not necessary; all of the kernels we consider are reversible.

\subsection{Permutation invariance}\label{app:lemma1}

\paragraph{Lemma 1 (permutation invariance).}
Let ${\cal S}_{\iter} = {\cal C}_{\iter} \cup \{\varphi\}$.
Under ${\cal H}_{0}$ (in the form of Eq.~\eqref{eq:h0-c} if the kernel depends on the other live points), and with the live points i.i.d.\ from $\pi_{\iter}$ given the threshold, the joint distribution of the $N - 1$ points of ${\cal S}_{\iter}$ given $\theta_{j}$ is permutation invariant.
Consequently, for any score $s(x, y)$:
(a) the rank of $s(\theta_{j}, \varphi)$ among $\{s(\theta_{j}, y)\}_{y \in {\cal S}_{\iter}}$ is uniform on $\{0, \dots, N - 2\}$;
(b) the centred score $s(\theta_{j}, \varphi) - (N - 1)^{-1}\sum_{y \in {\cal S}_{\iter}} s(\theta_{j}, y)$ has mean zero; and
(c) if $\theta_{j}$ is chosen uniformly from the survivors, independently of their positions, and $s(x, y) = s(y, x)$, the rank of $s(\theta_{j}, \varphi)$ among the scores of the other $N(N - 1)/2 - 1$ pairs of points of $\{\theta_{j}\} \cup {\cal S}_{\iter}$ is uniform on $\{0, \dots, N(N - 1)/2 - 1\}$, provided ties have probability zero.

\emph{Proof.}
Under ${\cal H}_{0}$, $\varphi$ is a draw from $\pi_{\iter}$ independent of all live points, and the controls\footnote{The controls are the other live points ${\cal C}_{\iter}$ defined in Section~\ref{sec:setup}. We use the shorter name only in formal statements and proofs.} are i.i.d.\ draws from $\pi_{\iter}$ independent of $\theta_{j}$.
Hence the $N - 1$ points are i.i.d.\ given $\theta_{j}$, which implies permutation invariance and (a) and (b).
For (c), $\theta_{j}$ is a uniformly chosen member of $N - 1$ i.i.d.\ survivors, so it is itself a draw from $\pi_{\iter}$ independent of the controls, and all $N$ points are i.i.d.
Their joint distribution is then unchanged by relabelling them, and every pair is the image of $(\theta_{j}, \varphi)$ under some relabelling, so every pair has the same distribution of rank. $\square$

\subsection{Positive kernels}\label{app:positive}

\paragraph{Definition (drift).}
For a symmetric score $k(x, y) = \kappa(x - y)$, the drift of Eq.~\eqref{eq:drift} is
\begin{equation}\label{eq:drift-formal}
    \Delta^{k}_{\iter}
    = \mathbb{E}_{J_{\iter}}[k(\theta_{j}, \varphi)] - \mathbb{E}_{P_{\iter}}[k(\theta_{j}, \theta_{l})]
    = \iint k \, d(J_{\iter} - P_{\iter}).
\end{equation}

\paragraph{Definition (positive $n$-step kernel).}
Write $L^{2}(\pi_{\iter})$ for the real- or complex-valued functions (``features'') of position with finite variance under $\pi_{\iter}$, and $\langle f, g \rangle_{\pi_{\iter}} = \mathbb{E}_{\pi_{\iter}}[f \bar{g}]$.
The kernel $K^{n}_{\iter}$ acts on features by $(K^{n}_{\iter} f)(x) = \mathbb{E}[f(\varphi) \,|\, \theta_{j} = x]$.
We write $\Pi$ for the kernel of a perfect sampler, $\Pi(x, \cdot) = \pi_{\iter}$, which ignores its starting point.
We call the $n$-step kernel $K^{n}_{\iter}$ \emph{positive} if $K_{\iter}$ is reversible and $A = K^{n}_{\iter} - \Pi$ is positive semi-definite, i.e.\
$\langle f, A f \rangle_{\pi_{\iter}} \ge 0$ for every $f \in L^{2}(\pi_{\iter})$, which is Eq.~\eqref{eq:positivity}.

\paragraph{Lemma 2 (even chain lengths are positive).}
If $K_{\iter}$ is reversible with respect to $\pi_{\iter}$, then $K^{2m}_{\iter}$ is positive for every $m \ge 1$.

\emph{Proof.}
Reversibility makes $K_{\iter}$ self-adjoint on $L^{2}(\pi_{\iter})$ ($\langle f, K_{\iter} g \rangle_{\pi_{\iter}} = \langle K_{\iter} f, g \rangle_{\pi_{\iter}}$, which is detailed balance written for features), and $K^{m}_{\iter}\Pi = \Pi K^{m}_{\iter} = \Pi = \Pi^{2}$, so $K^{2m}_{\iter} - \Pi = (K^{m}_{\iter} - \Pi)^{2}$ and $\langle f, (K^{2m}_{\iter} - \Pi) f\rangle = ||(K^{m}_{\iter} - \Pi) f||^{2} \ge 0$. $\square$

Some samplers have a stronger property: the one-step kernel $K_{\iter}$ is itself a positive operator ($\langle f, (K_{\iter} - \Pi) f \rangle_{\pi_{\iter}} \ge 0$ for every $f$).
Then $K^{n}_{\iter} - \Pi = (K_{\iter} - \Pi)^{n}$ is positive semi-definite for every $n$, not only even $n$.

\subsection{Sufficiency}\label{app:prop1}

\paragraph{Proposition 1 (sufficiency).}
Suppose that
(i) $K^{n}_{\iter}$ is positive in the sense of Eq.~\eqref{eq:positivity};
(ii) the score has the representation
\begin{equation}\label{eq:score-representation}
    \kappa(r) = a + \int_{\mathbb{R}^{D}} \left[\cos(\xi \cdot r) - 1\right] \mu(d\xi),
\end{equation}
for a constant $a$ and a symmetric measure $\mu$ on $\mathbb{R}^{D} \setminus \{0\}$ (a non-negative weighting of wavevectors, the same for $\xi$ and $-\xi$, whose total weight may be infinite) with $\int \min(1, |\xi|^{2})\, \mu(d\xi) < \infty$ (so that the integral converges) and full support (positive weight in every neighbourhood of every wavevector; when the score has a Fourier transform, $\mu(d\xi) = \tilde{k}(\xi)\, d^{D}\xi$ as in Eq.~\eqref{eq:score-fourier}); and
(iii) $\iint |k| \, d(J_{\iter} + P_{\iter}) < \infty$.
Then $\Delta^{k}_{\iter} \ge 0$, with equality if and only if ${\cal H}_{0}$ holds.

\emph{Proof.}
Since $1 - \cos(\xi \cdot r) \ge 0$, Tonelli's theorem gives $\iiint [1 - \cos(\xi \cdot (x - y))]\, \mu(d\xi)\, d(J_{\iter} + P_{\iter}) = \iint (a - k)\, d(J_{\iter} + P_{\iter})$, which is finite by (iii).
We may therefore substitute Eq.~\eqref{eq:score-representation} into Eq.~\eqref{eq:drift-formal} and exchange the order of integration.
$J_{\iter} - P_{\iter}$ has total mass zero (both distributions integrate to one), so the constants $a$ and $-1$ integrate to zero, and
\begin{align}
    \Delta^{k}_{\iter} &= \int \mu(d\xi)\, \iint \cos(\xi \cdot (x - y))\, (J_{\iter} - P_{\iter})(dx, dy) \nonumber\\
    &= \int \mu(d\xi) \, g(\xi),
    \qquad g(\xi) = \langle e_{\xi}, A \, e_{\xi} \rangle_{\pi_{\iter}}, \label{eq:drift-spectral-formal}
\end{align}
where $e_{\xi}(x) = e^{\mathrm{i} \xi \cdot x}$ and we have used that $\mu$ is symmetric and $A$ is self-adjoint.
Since $g(\xi) = C(\xi)$ of Eq.~\eqref{eq:cross-power}, this is Eq.~\eqref{eq:drift-spectral}.
Each $g(\xi) \ge 0$ by (i), so $\Delta^{k}_{\iter} \ge 0$.
The function $g$ is continuous (by dominated convergence, since $|e_{\xi}| = 1$ and $A$ is bounded on $L^{2}(\pi_{\iter})$).
If $\Delta^{k}_{\iter} = 0$ and $g(\xi_{0}) > 0$ for some $\xi_{0}$, then $g > 0$ on a neighbourhood of $\xi_{0}$, which has positive $\mu$-measure because $\mu$ has full support, a contradiction.
Hence $g(\xi) = ||A^{1/2} e_{\xi}||^{2} = 0$ for every $\xi$.
The $e_{\xi}$ span a dense subspace of $L^{2}(\pi_{\iter})$, by uniqueness of the Fourier transform.
The converse is Lemma~1(b). $\square$

On a bounded parameter space $g$ is real-analytic (equal to its Taylor series, so it cannot vanish on an open region without vanishing everywhere), so it is enough for the support of $\mu$ to have non-empty interior ($\mu$ gives positive weight to some open region of wavevectors).

\paragraph{A quantitative version.}
A finite run can only show that the drift is small, not that it is zero.
If $\mu(d\xi) = m(\xi)\, d\xi$ with $m > 0$, Eq.~\eqref{eq:drift-spectral-formal} and the Cauchy--Schwarz inequality give, for any feature $f(x) = \int \hat{f}(\xi)\, e^{\mathrm{i} \xi \cdot x}\, d\xi$,
\begin{equation}\label{eq:quantitative-formal}
    {\rm Cov}\left(f(\theta_{j}), f(\varphi)\right) \le \Delta^{k}_{\iter} \int \frac{|\hat{f}(\xi)|^{2}}{m(\xi)}\, d\xi.
\end{equation}
A small drift therefore bounds the dependence only in features that vary slowly compared with the length scale of the score.
For the Gaussian score $m(\xi) \propto e^{-h^{2}|\xi|^{2}/2}$, so features that vary on scales much shorter than $h$ are effectively unconstrained, which is why we also test several bandwidths at once (Section~\ref{sec:multi-scale}).

\paragraph{Which scores qualify.}\label{app:scores-qualify}
The Gaussian score $e^{-||x - y||^{2}/2h^{2}}$ has the form of Eq.~\eqref{eq:score-representation} with a finite $\mu$ of full support ($a$ is the total mass of $\mu$).
The energy-distance score $-||x - y||^{\alpha}$ with $0 < \alpha < 2$ has $a = 0$ and $\mu(d\xi) = C_{\alpha, D}\, |\xi|^{-D-\alpha} d\xi$ for a positive constant $C_{\alpha, D}$~\citep{Sejdinovic2013}, where $D$ is the dimension of the parameter space.
Any fixed positive-definite linear map applied before taking the norm (for example a diagonal Mahalanobis scaling) preserves these properties.
The endpoints are excluded deliberately.
At $\alpha = 2$, $-||x - y||^{2} = 2 x \cdot y$ plus single-argument terms, so $\Delta = 2\,{\rm tr}\,{\rm Cov}(\theta_{j}, \varphi)$ only sees linear correlation of the coordinates.
In terms of Eq.~\eqref{eq:score-representation}, all of its weight sits at zero frequency, so it is blind to dependence at every other frequency.
For $\alpha > 2$ the score is not conditionally positive definite (it has no representation of the form of Eq.~\eqref{eq:score-representation}).

\paragraph{The log score.}
The log-distance score $-\log||x - y||$ does not have the form of Eq.~\eqref{eq:score-representation} with an absolutely convergent integral, but it is the limit of rescaled energy-distance scores, $(1 - ||r||^{\alpha})/\alpha \to -\log||r||$ as $\alpha \to 0$.
On a bounded region, $|(1 - ||r||^{\alpha})/\alpha| \le |\log||r||| + C$ for $0 < \alpha \le 1$ and a constant $C$, so if (iii) holds for the log score, dominated convergence gives $\Delta^{\log}_{\iter} = \lim_{\alpha \to 0} \Delta^{(\alpha)}_{\iter}/\alpha \ge 0$, where $\Delta^{(\alpha)}_{\iter}$ is the energy-distance drift.
For equality, $\Delta^{(\alpha)}_{\iter}/\alpha = (C_{\alpha, D}/\alpha) \int |\xi|^{-D-\alpha} g(\xi)\, d\xi$ with $C_{\alpha, D}/\alpha$ tending to a positive constant, so by Fatou's lemma $\Delta^{\log}_{\iter} = 0$ implies $\int |\xi|^{-D} g(\xi)\, d\xi = 0$, hence $g = 0$ and ${\cal H}_{0}$ holds as before.
Condition (iii) is essential here: for a chain that returns its start point with positive probability, $-\log||x - y||$ is infinite on a set of positive $J_{\iter}$-probability and $\Delta^{\log}_{\iter} = +\infty$.
Since any Metropolis chain of finite length can reject every proposal, this is why we base the test on a bounded score in practice (Section~\ref{sec:choice-of-score}).

\subsection{Proposals built from the other live points}\label{app:prop2}

\paragraph{Proposition 2 (proposals built from the other live points).}
Let the kernel depend on the controls and the dead point, collectively $c$, as in differential-evolution moves $y \to y + \gamma(\theta_{a} - \theta_{b})$ with $\theta_{a}, \theta_{b} \in {\cal C}_{\iter}$, or ellipsoids fit to the controls.
Suppose that, for every fixed $c$, $K_{\iter, c}$ is reversible with respect to $\pi_{\iter}$, $K^{n}_{\iter, c}$ is positive, and $K_{\iter, c}$ does not otherwise depend on $\theta_{j}$.
Let $k$ satisfy (ii) and (iii).
Then $\Delta^{k}_{\iter} \ge 0$, with equality if and only if ${\cal H}_{0}$ holds in the form of Eq.~\eqref{eq:h0-c}, i.e.\ $\varphi \sim \pi_{\iter}$ independently of the start point \emph{and} of every other live point.

\emph{Proof.}
Given the dead point, the survivors are i.i.d.\ from $\pi_{\iter}$, so $\theta_{j} \sim \pi_{\iter}$ independently of $c$.
For fixed $c$, Proposition~1 applies to $J_{\iter, c}(dx, dy) = \pi_{\iter}(dx) K^{n}_{\iter, c}(x, dy)$ and gives $\Delta_{\iter, c} \ge 0$.
The control $\theta_{l}$ in Eq.~\eqref{eq:drift-formal} is also independent of $\theta_{j}$, so $\Delta^{k}_{\iter} = \mathbb{E}_{c}[\Delta_{\iter, c}] \ge 0$.
Equality requires $K^{n}_{\iter, c}(x, \cdot)$ not to depend on $x$ for almost every $c$.
By invariance, $\int \pi_{\iter}(dx) K^{n}_{\iter, c}(x, \cdot) = \pi_{\iter}$, so that common distribution is $\pi_{\iter}$ itself, which does not depend on $c$ either. $\square$

\subsection{Whole runs}\label{app:cor1}

\paragraph{Corollary 1 (whole run).}
Suppose the initial live points are drawn i.i.d.\ from the prior and every iteration satisfies the conditions of Proposition~1 or~2.
Then all live sets are i.i.d.\ from their constrained priors if and only if $\Delta^{k}_{\iter} = 0$ for every $\iter$.
The first iteration at which ${\cal H}_{0}$ fails has $\Delta^{k}_{\iter} > 0$.

\emph{Proof.}
If $\Delta^{k}_{\iter} = 0$ at every iteration, then by induction the live points going into each iteration are i.i.d., so Proposition~1 or~2 gives ${\cal H}_{0}$ and the new live set is again i.i.d.
Conversely, if every live set is i.i.d., the expected sum of $k$ over all pairs of points in the new live set takes the value it has for independent draws.
Pairs that do not involve $\varphi$ already have this value, and so does each pair $(\theta_{l}, \varphi)$ with $\theta_{l}$ a control, because $\varphi \sim \pi_{\iter}$ given the controls.
The remaining pair $(\theta_{j}, \varphi)$ must therefore have it too, which is $\Delta^{k}_{\iter} = 0$.
Finally, the live points going into the first iteration at which ${\cal H}_{0}$ fails are correctly distributed, so Proposition~1 or~2 gives $\Delta^{k}_{\iter} > 0$. $\square$

\subsection{The distance insertion index}\label{app:index}

\paragraph{Corollary 2 (distance insertion index).}
Let $||\cdot||$ be a fixed norm (for example after a fixed diagonal rescaling), $d_{\varphi} = ||\theta_{j} - \varphi||$, and $F_{\iter}(\ell) = {\rm Pr}(||x - y|| < \ell)$ for $x, y$ drawn independently from $\pi_{\iter}$.
Suppose the controls are i.i.d.\ from $\pi_{\iter}$ and independent of $(\theta_{j}, \varphi)$, which holds under the conditions of Proposition~1, and under those of Proposition~2 when the controls are the test set of Section~\ref{sec:ensemble} and everything is conditioned on the proposal set.
Then:
(a) if $(a_{1}, b_{1}), \dots, (a_{Q}, b_{Q})$ are disjoint pairs of controls, chosen independently of their positions, the number $R'$ of these pairs with $||a_{q} - b_{q}|| < d_{\varphi}$ satisfies $R' \,|\, d_{\varphi} \sim {\rm Binomial}(Q, F_{\iter}(d_{\varphi}))$;
(b) as $N \to \infty$ with $\pi_{\iter}$ and the kernel held fixed, the distance insertion index divided by the number of reference pairs, $R_{\iter} / [N(N - 1)/2 - 1]$, converges in probability to $F_{\iter}(d_{\varphi})$;
(c) if $R'$ is uniform on $\{0, \dots, Q\}$ for every $Q$, or if $R_{\iter} / [N(N - 1)/2 - 1]$ converges in distribution to the uniform distribution on $[0, 1]$, then $d_{\varphi}$ has the distribution function $F_{\iter}$, so $\Delta^{k}_{\iter} = 0$ for every score $k(x, y) = \kappa(||x - y||)$ satisfying (iii), and under the conditions of Proposition~1 or~2, ${\cal H}_{0}$ holds.

\emph{Proof.}
(a) Given $d_{\varphi}$, the indicators of $||a_{q} - b_{q}|| < d_{\varphi}$ are independent with mean $F_{\iter}(d_{\varphi})$.
(b) Of the $N(N - 1)/2 - 1$ reference pairs, $(N - 2)(N - 3)/2$ are pairs of controls, and given $(\theta_{j}, \varphi)$ the fraction of these closer together than $d_{\varphi}$ has mean $F_{\iter}(d_{\varphi})$, and since each pair of controls shares a point with only $O(N)$ of the $O(N^{2})$ others, and pairs that share no point are independent, its variance is $O(1/N)$, so it converges in probability to $F_{\iter}(d_{\varphi})$; the remaining $2(N - 2)$ pairs, which contain $\theta_{j}$ or $\varphi$, are a fraction $O(1/N)$ of the total.
(c) Write $U = F_{\iter}(d_{\varphi})$.
By (a), ${\rm Pr}(R' = r) = \binom{Q}{r} \langle U^{r} (1 - U)^{Q - r} \rangle$, and this is $1/(Q + 1)$ for every $r$ if and only if $\langle U^{\nu} \rangle = 1/(\nu + 1)$ for $\nu = 1, \dots, Q$.
If this holds for every $Q$, all moments of $U$ match those of the uniform distribution, so $U$ is uniform, because a distribution on $[0, 1]$ is determined by its moments.
By (b), the second condition also gives that $U$ is uniform.
Since $F_{\iter}$ is non-decreasing, ${\rm Pr}(d_{\varphi} < \ell) \le {\rm Pr}(U \le F_{\iter}(\ell)) = F_{\iter}(\ell)$ and ${\rm Pr}(d_{\varphi} \ge \ell) \le {\rm Pr}(U \ge F_{\iter}(\ell)) = 1 - F_{\iter}(\ell)$, so ${\rm Pr}(d_{\varphi} < \ell) = F_{\iter}(\ell)$ for every $\ell$, and $d_{\varphi}$ has the same distribution as the distance between two independent draws from $\pi_{\iter}$.
Every score of the form $\kappa(||x - y||)$ then has the same mean for $(\theta_{j}, \varphi)$ as for $(\theta_{j}, \theta_{l})$, so $\Delta^{k}_{\iter} = 0$, and applying Proposition~1 or~2 to the Gaussian score with the same norm gives ${\cal H}_{0}$. $\square$

\bsp
\label{lastpage}
\end{document}